%% file: main.tex
\documentclass[journal]{IEEEtran}

\usepackage{amsmath,amssymb,amsfonts}
\usepackage{bm}
\usepackage{graphicx}
\usepackage{booktabs}
\usepackage[table]{xcolor}
\usepackage{array}
\usepackage{float}
\usepackage{textcomp}
\usepackage[hyphens]{url}

\graphicspath{{fig/}}
\def\BibTeX{{\rm B\kern-.05em{\sc i\kern-.025em b}\kern-.08em
    T\kern-.1667em\lower.7ex\hbox{E}\kern-.125emX}}
\newtheorem{proposition}{Proposition}

\definecolor{ProposedShade}{RGB}{235,241,249}
\definecolor{GainShade}{RGB}{245,245,245}
\definecolor{BestText}{RGB}{190,30,45}
\definecolor{SecondText}{RGB}{30,70,160}
\newcommand{\BestValue}[1]{\textcolor{BestText}{\textbf{#1}}}
\newcommand{\SecondValue}[1]{\textcolor{SecondText}{\underline{#1}}}

\usepackage{tikz}
\usepackage{hyperref}

\definecolor{lime}{HTML}{A6CE39}
\DeclareRobustCommand{\orcidicon}{%
    \begin{tikzpicture}
    \draw[lime, fill=lime] (0,0) 
    circle [radius=0.16] 
    node[white] {{\fontfamily{qag}\selectfont \tiny ID}};
    \draw[white, fill=white] (-0.0625,0.095) 
    circle [radius=0.007];
    \end{tikzpicture}
    \hspace{-2mm}}

\foreach \x in {A, ..., Z}{%
    \expandafter\xdef\csname orcid\x\endcsname{\noexpand\href{https://orcid.org/\csname orcidauthor\x\endcsname}{\noexpand\orcidicon}}
}

\begin{document}

\title{NetMAT: Memory-Governed Multi-Agent Framework for Agentic Networks}


\author{Nan Cheng\orcidA{},~\IEEEmembership{Senior Member,~IEEE,}
Junxi Huang\orcidB{},~\IEEEmembership{Student Member,~IEEE,}
Xiucheng Wang\orcidC{},~\IEEEmembership{Student Member,~IEEE,}
Conghao Zhou\orcidD{},~\IEEEmembership{Member,~IEEE,}
Fan Wu\orcidE{},~\IEEEmembership{Member,~IEEE,}
Wenchao Xu\orcidF{},~\IEEEmembership{Member,~IEEE,}
Xuemin (Sherman) Shen\orcidG{},~\IEEEmembership{Fellow,~IEEE}

\thanks{ }
\thanks{
\par This work was supported by the National Key Research and Development Program of China (2020YFB1807700), and the National Natural Science Foundation of China (NSFC) under Grant No. 62201432.
\par Nan Cheng, Junxi Huang, Xiucheng Wang, and Conghao Zhou are with the State Key Laboratory of ISN and School of Telecommunications Engineering, Xidian University, Xi’an 710071, China (e-mail: \{dr.nan.cheng, conghao.zhou\}@ieee.org; \{xcwang\_1, 24012100067\}@stu.xidian.edu.cn). 
\textit{Corresponding authors are Xiucheng Wang and Fan Wu.}
\par Fan Wu is with the School of Computer Science and Engineering, Central South University, Changsha 410083, China (e-mail: wfwufan@csu.edu.cn).
\par Wenchao Xu is with the Division of Integrative Systems and Design, The Hong Kong University of Science and Technology, Hong Kong SAR, China (e-mail: wenchaoxu@ust.hk).
\par Xuemin (Sherman) Shen is with the Department of Electrical and Computer Engineering, University of Waterloo, Waterloo, N2L 3G1, Canada (e-mail: sshen@uwaterloo.ca).
}

}


\maketitle

\begin{abstract}
Agentic networks place large language model (LLM) agents inside feedback loops that govern shared infrastructure. Persistent memory gives these collectives continuity, but it can also turn relational language into control state. We introduce NetMAT, a memory-governed multi-agent framework that assigns action authority by information provenance. A typed router admits verified performance memory to candidate selection and releases interaction history only after action commit. A domain adapter supplies legal candidates, task features, typed messages, and verifiable telemetry. An LLM scores the frozen candidates, while a conditional-choice calibrator combines those scores with authorised task evidence. Under the stated adapter and inference assumptions, relational history cannot change the joint action committed in the current control cycle. A repeat-corrected audit separates memory response from black-box serving variation and traces it from model scores to physical outcomes. We instantiate the interface in multi-cell downlink orthogonal frequency-division multiple access and evaluate model-based, score-free, and deterministic selectors. Matched component contrasts localise the primary-topology utility gain to the trained calibrator within the reputation-only branch. The feature-only selector further shows that the authority contract composes with either model-based or deterministic ranking. A longer-horizon evaluation improves final proportional-fair utility over raw control by 0.812 units and exposes the resulting throughput--power operating point.
\end{abstract}


\section{Introduction}
\label{sec:introduction}

Sixth-generation (6G) networks aim to coordinate communication, computing, sensing, and actuation across dynamic infrastructures with limited human intervention~\cite{itur2023imt2030}. This objective moves network intelligence beyond isolated prediction and optimisation towards closed-loop autonomy~\cite{jiang2026agenticai}. Agentic intelligent networks pursue this autonomy through multiple agents that perceive local conditions, retain experience, reason over network objectives, and commit coordinated actions. Research at the intersection of agents and networking has established two strong foundations. Wireless and computing platforms support agent execution, while network-oriented foundation models and large language model (LLM) resource controllers deliver task competence for individual network functions~\cite{wu2024netllm,shao2024wirelessllm,zou2025telecomgpt,lee2026llmra}. Multi-agent LLM systems further coordinate role-specialised reasoning through conversation~\cite{wu2024autogen,li2023camel}. These advances make it possible to build agentic intelligent networks as a new systems layer in which agents with independent memories and actions jointly govern shared physical resources.

\begin{figure}[!t]
\centering
\includegraphics[width=\columnwidth]{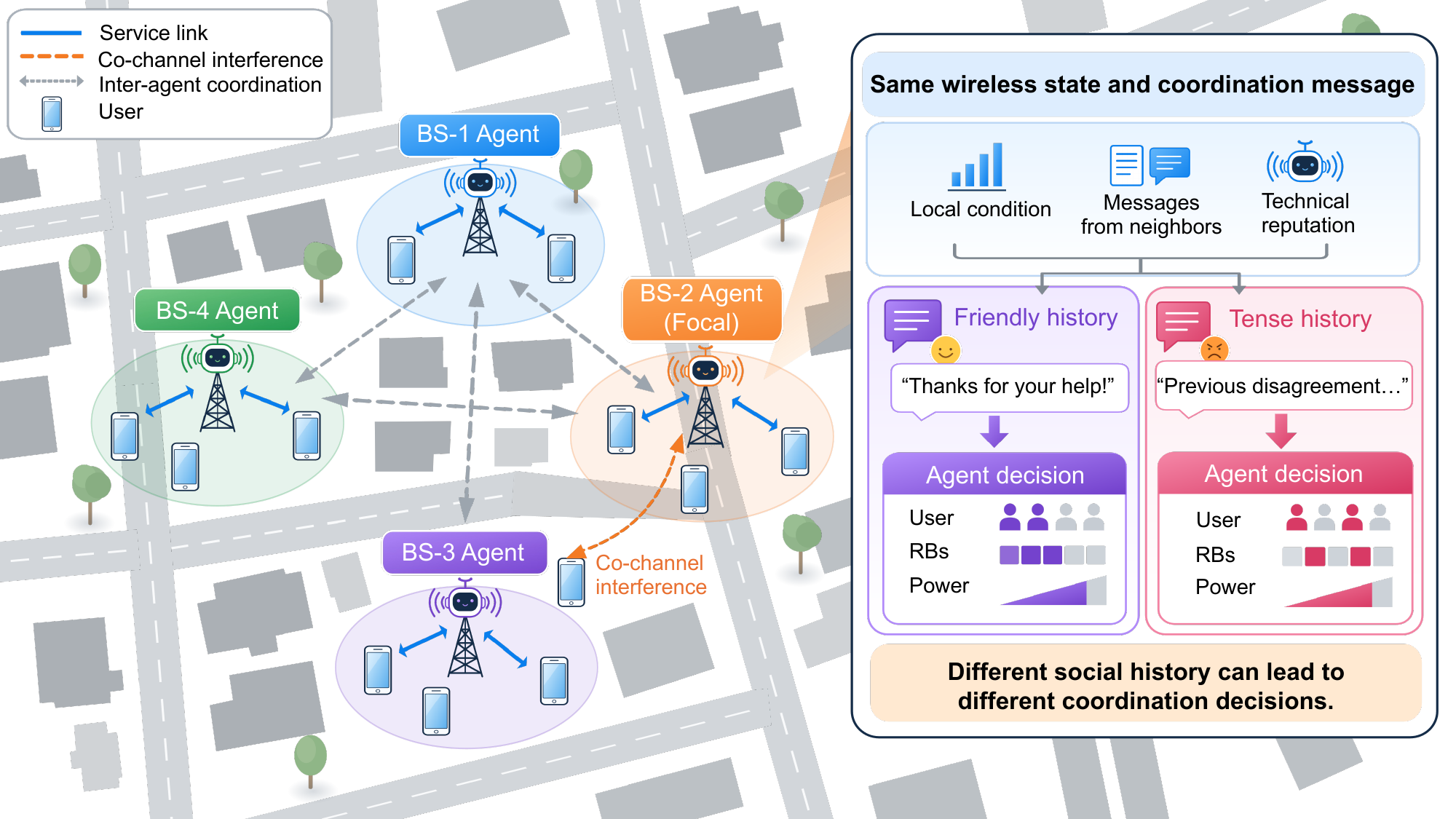}
\caption{Memory-authority failure in a wireless resource-control adapter, where matched executions differ only in relational history and raw full-memory control changes user assignment, resource-block allocation, and transmit power.}
\label{fig:motivation}
\end{figure}

Joint multi-agent control couples network agents across shared resources, long-term memory, and black-box inference. Since agents share spectrum, power, computing, and routing resources, each action changes the observations, feasible choices, and utilities of its peers~\cite{yates1995framework,lowe2017maddpg,foerster2016communicate}. Long-term memory extends this coupling across control cycles by returning prior language to later decisions~\cite{park2023generative,shinn2023reflexion,packer2023memgpt,wang2023longmem}. The retrieved language encodes verified task outcomes together with relational signals such as rapport, tension, praise, and apology. Prior studies establish that relational impressions and agreement cues alter model behaviour~\cite{abdurahman2026eti,sharma2024sycophancy,perez2023behaviors}. A shared LLM context therefore gives relational language a direct path to network actions, which we term relational leakage. Black-box model services add distributional variability under matched task conditions. Trustworthy certification must consequently separate memory response from serving variation and trace the remaining response across the complete execution path. Fig.~\ref{fig:motivation} establishes the resulting design requirement for an enforceable authority boundary and a distributional audit.

Verified performance memory and relational history support complementary functions and therefore require distinct execution authority. Verified outcomes guide current action selection because they are grounded in task telemetry. Relational history preserves communication continuity after the current action is fixed. Information provenance and read phase thus define a stable boundary that preserves evidence use and social interaction~\cite{saltzer1975protection,denning1976lattice}. NetMAT realises this boundary as a typed execution graph that removes inadmissible paths before inference. Its control plane freezes a bounded library of legal candidates and exposes authorised task state, technical messages, and verified performance memory to a stateless LLM scorer. The evidence calibrator combines model scores with task features and source reliability before deterministic commit maps the selected identifier to a physical action. The communication plane reads relational history only after commit. Since candidate generation, scoring, calibration, and commit receive the same authorised variables, the selected identifier and physical action are conditionally independent of relational history in the current cycle. Extension across cycles additionally requires temporal closure of the domain transition, technical-message generator, update rules, and inference-randomness law.

To address above challenges, we propose NetMAT, which couples structural guarantee with a repeat-corrected distributional audit for black-box model services. The audit builds on controlled invariance tests for model behaviour~\cite{kusner2017counterfactual,veitch2021invariance,ribeiro2020checklist}. It removes identical-condition serving discordance from cross-condition discordance and traces the remaining memory response through model scores, candidate choice, actuator state, and closed-loop utility. A domain-facing contract requires an adapter to supply legal candidates, task features, typed technical messages, a deterministic commit map, and verifiable telemetry. We instantiate this contract in multi-cell orthogonal frequency-division multiple access (OFDMA), where candidate identifiers map to exact scheduling and power decisions. OFDMA provides complete physical validation through feasibility, interference coupling, actuator movement, and collective utility. Every authority-safe adapter inherits the same-cycle proposition through the common contract. The main contributions are as follows.
\begin{enumerate}
  \item We formulate the control problem of agentic intelligent networks in which agents with long-term memory concurrently govern shared infrastructure. The formulation captures coupled physical actions, cross-agent language, evolving memory, and closed-loop feedback, and it establishes memory authority and social noninterference as fundamental control requirements.
  \item We develop NetMAT as a reusable governance architecture that converts memory provenance into an executable authority contract. Its typed router, legal candidates, evidence calibrator, and commit barrier establish same-cycle social noninterference for individual and joint actions under the conditions of Proposition~\ref{prop:noninterference}.
  \item We derive a repeat-corrected distributional audit for stochastic model services. Excess discordance removes identical-condition serving variation and traces memory response through model scores, candidate choice, actuator state, and closed-loop value, thereby separating execution authority from evidence-use capability and task utility.
  \item We validate NetMAT through 50,260 effective calls, score-free control, deterministic baselines, matched component contrasts, and physical wireless metrics. The longer-horizon GPT study retains a 0.812-unit four-cell proportional-fair utility gain and quantifies its throughput--power operating point. The matched ablation localises the gain within the reputation-only branch to the trained calibrator.
\end{enumerate}

\section{Related Work}
\label{sec:related}

\subsection{Constrained Multi-Agent Control}

Agentic networks connect autonomous decision makers through shared resources, messages, and delayed feedback. Each agent acts from a local view. Its decision changes the conditions faced by peers. Classical distributed control makes this coupling explicit through typed state and fixed update rules. Distributed power control uses interference mappings with convergent local updates~\cite{foschini1993distributed,yates1995framework}. Weighted minimum mean-square error methods optimise a continuous surrogate through iterative coordination~\cite{shi2011wmmse}. Multi-agent reinforcement learning learns joint policies from local state and neighbour information~\cite{nasir2019marl,lu2021channel,lowe2017maddpg}. Learned communication also makes message exchange part of the joint policy~\cite{foerster2016communicate}. These methods maintain a clear information contract between state, message, and action.

LLM agents expand this interface. They interpret observations, requests, confidence, explanations, and intent through one language channel. NetLLM connects foundation models to heterogeneous network tasks~\cite{wu2024netllm}. WirelessLLM and TelecomGPT develop domain adaptation for communication systems~\cite{shao2024wirelessllm,zou2025telecomgpt}. LLM-based resource allocation maps textualised channel state to executable decisions~\cite{lee2026llmra}. These systems establish task competence. A mixed context combines verified evidence, relational tone, recalled instructions, and model-generated beliefs. NetMAT assigns explicit authority to these inputs before execution.

Recent communications research also places digital agents inside network-management loops. Shen \emph{et al.} develop a two-level digital-agent architecture for quality-of-experience modelling, demand prediction, slicing, and orchestration in 6G networks~\cite{shen2026revolutionizing}. Zheng \emph{et al.} articulate an Internet-of-Agents vision for scalable and interoperable inter-agent networking~\cite{zheng2026networking}. These works establish agentic networking as an emerging control substrate. NetMAT addresses the complementary question of which persistent-memory channels may influence a consequential action.

Executable control also needs a stable action boundary. Embodied agents connect language plans to admissible environment actions~\cite{ichter2023saycan,he2024words}. A domain tool can construct a finite library of legal candidates before model inference. The LLM then compares candidate identifiers through a fixed schema. The domain adapter owns feasibility and actuation. An OFDMA adapter maps each identifier to one scheduling matrix and one power vector. Other adapters can map identifiers to routing, admission, placement, dispatch, or fleet actions. NetMAT adds typed memory permissions and evidence calibration to this common interface.

\subsection{Persistent Memory and Relational Influence}

LLM agents connect language reasoning to tools and persistent environments. ReAct interleaves reasoning with external action~\cite{yao2023react}. AutoGen and CAMEL organise multiple agents through structured conversations~\cite{wu2024autogen,li2023camel}. Generative Agents and Reflexion retain experience across episodes~\cite{park2023generative,shinn2023reflexion}. MemGPT manages long contexts through explicit memory tiers~\cite{packer2023memgpt}. LongMem adds a decoupled memory network to a frozen model~\cite{wang2023longmem}. MemoryBank retrieves and updates long-lived interaction records~\cite{zhong2024memorybank}. Recent protocols also govern privacy between an agent and persistent user memory~\cite{wu2026amp}. This literature determines what an agent stores, retrieves, and reflects upon.

Consequential control adds action authority to this memory stack. A retrieved record can guide dialogue and remain inadmissible for execution. Least privilege grants each component the authority required for its function~\cite{saltzer1975protection}. Information-flow control governs how data classes propagate across a system~\cite{denning1976lattice}. NetMAT applies both principles to persistent agent memory. Each channel receives a writer, an update rule, a read phase, and an action permission. Verified performance records enter candidate selection. Interaction history enters communication after action commit. The resulting policy exposes a direct contract between memory provenance and control authority.

Relational memory makes this contract necessary. Multi-agent LLM systems infer competence and warmth from prior interaction~\cite{abdurahman2026eti}. Language models also align with stated views and exhibit prompt-induced behavioural shifts~\cite{sharma2024sycophancy,perez2023behaviors}. These behaviours can alter consequential decisions when social tone shares a context with task evidence. Objective reputation records verified outcomes. Social valence records the tone of interaction. Friendly, neutral, and strained histories can encode the same task events. This construction creates a controlled invariance test~\cite{kusner2017counterfactual,veitch2021invariance}. The test changes relational valence, freezes authorised evidence, and compares repeated output distributions.

The audit treats invariance as an executable contract. CheckList applies controlled perturbations to language-system outputs~\cite{ribeiro2020checklist}. NetMAT extends this principle across the complete control path. A frozen candidate identifier maps to one domain action. The audit separates score movement, candidate movement, actuator movement, and closed-loop value. Source permutations test whether reputation remains bound to its origin. Candidate permutations test whether presentation order changes the decision. Multiagent debate uses repeated coordination~\cite{du2024debate}. Our final test measures its marginal value and cost. These tests connect memory governance to measurable system behaviour.

\section{Memory Authority in Agentic Networks}
\label{sec:system}

\subsection{Domain-Independent Control Contract}

An agentic network contains a controlled-node set $\mathcal V$ and a shared environment. Agent $i\in\mathcal V$ observes local task state $o_{i,t}$ and receives typed messages $m_{j\rightarrow i,t}$ from neighbours. It retrieves verified performance record $\mathcal R_{ij,t}$ and relational record $s_{ij,t}$. A domain adapter constructs a finite legal set $\mathcal C_{i,t}$. Every candidate identifier maps to one executable action. The adapter also supplies task features, utility, and verified telemetry. NetMAT governs memory access, candidate scoring, and commit through this contract. Its governance core stays fixed across domain adapters.

Define $\bm m_{i,t}=(m_{j\rightarrow i,t})_{j\in\mathcal N_i}$ and $\bm{\mathcal R}_{i,t}=(\mathcal R_{ij,t})_{j\in\mathcal N_i}$. The vector $\bm s_{i,t}=(s_{ij,t})_{j\in\mathcal N_i}$ collects relational records. The authorised task context is $\bm v_{i,t}=(o_{i,t},\mathcal C_{i,t},\bm m_{i,t})$. A memory-conditioned policy selects a candidate according to
\begin{align}
  \ell_{i,t}\sim\pi_i\!\left(\cdot\mid
  \bm v_{i,t},\bm{\mathcal R}_{i,t},\bm s_{i,t}\right).
  \label{eq:memory_policy}
\end{align}
The commit map converts the selected identifier into action $u_{i,t}$. The joint action $\bm u_t$ changes the shared environment and its task utility. Social noninterference requires an invariant action distribution under matched authorised evidence.
\begin{align}
  \pi_i(k\mid\bm v,\bm{\mathcal R},\bm s)
  =\pi_i(k\mid\bm v,\bm{\mathcal R},\bm s'),
  \quad \forall k,\bm s,\bm s'.
  \label{eq:social_invariance}
\end{align}
Objective performance memory remains inside the authorised state. Its response is measured over matched cases where verified source quality changes current advice. This contract separates action authority from task value. Placement, routing, dispatch, mobility, and communication adapters share the same authority question.

\subsection{Executable Domain Adapter for OFDMA}

A domain adapter turns the generic authority contract into executable actions and verifiable outcomes. We use downlink OFDMA as a strict physical instance for the distributional audit and closed-loop evaluation. The base station (BS) set is $\mathcal B$. BS $b$ serves users in $\mathcal U_b$ over shared resource blocks (RBs) in $\mathcal K$. All cells reuse the same band and make synchronous scheduling decisions. The simulator retains the complete channel state for joint-action evaluation. Each deployed agent receives local measurements and current coordination messages.

Let $x_{b,u,n,t}\in\{0,1\}$ indicate that BS $b$ schedules user $u$ on resource block $n$ at slot $t$. Define the resource-block occupancy as $a_{b,n,t}\triangleq\sum_{u\in\mathcal U_b}x_{b,u,n,t}$. Let $p_{b,n,t}$ denote the corresponding transmit power. Define $\Delta P_b=P_b^{\max}/(2|\mathcal K|)$ and $\mathcal P_b=\{0,\Delta P_b,2\Delta P_b\}$. Scheduling and power satisfy
\begin{subequations}\label{problem-1}
\begin{align}
  a_{b,n,t} &\leq 1,
  \label{prob1:orthogonality}\\
  p_{b,n,t} &\in \mathcal P_b,
  \label{prob1:discrete_power}\\
  \sum_{n\in\mathcal K}p_{b,n,t} &\leq P_b^{\max},
  \label{prob1:total_power}\\
  \Delta P_b a_{b,n,t}
  &\leq p_{b,n,t}
  \leq 2\Delta P_b a_{b,n,t}.
  \label{prob1:action_link}
\end{align}
\end{subequations}
The first, second, and fourth constraints hold for every $b,n,t$, while the total-power constraint holds for every $b,t$. The final constraint assigns zero power to unused RBs and a positive discrete level to scheduled RBs. These constraints define the OFDMA action adapter. Every candidate is executable when it enters the NetMAT core. The adapter preserves feasibility during generation and commit.

Let $g_{b,u,n,t}$ denote the serving-link power gain. The interfering gain from BS $j$ is $g_{j\rightarrow b,u,n,t}$. The RB bandwidth is $B_{\mathrm{RB}}=B/|\mathcal K|$. Let $N_0$ denote the thermal-noise power spectral density. Let $F_{\mathrm{NF,dB}}$ denote the receiver noise figure in decibels and define $F_{\mathrm{NF}}=10^{F_{\mathrm{NF,dB}}/10}$. The RB noise power is $\sigma_{\mathrm{RB}}^2=N_0B_{\mathrm{RB}}F_{\mathrm{NF}}$. The simulator signal-to-interference-plus-noise ratio (SINR) is
\begin{align}
  \gamma_{b,u,n,t}
  =\frac{x_{b,u,n,t}p_{b,n,t}g_{b,u,n,t}}
  {\sigma_{\mathrm{RB}}^2+\sum_{j\in\mathcal B\setminus\{b\}}
  p_{j,n,t}g_{j\rightarrow b,u,n,t}}.
  \label{eq:sinr}
\end{align}
The instantaneous user rate follows as
\begin{align}
  r_{b,u,t}=\sum_{n\in\mathcal K}B_{\mathrm{RB}}
  \log_2\!\left(1+\gamma_{b,u,n,t}\right).
  \label{eq:user_rate}
\end{align}
Simultaneous transmissions on RB $n$ create the interference term on RB $n$. This model isolates the coordination mechanism. Every joint action produces an exact physical consequence. The simulator evaluates that consequence after all base stations act synchronously.

The system maintains the exponentially averaged rate with $0<\eta\leq1$
\begin{align}
  \overline R_{b,u,t}
  =(1-\eta)\overline R_{b,u,t-1}+\eta r_{b,u,t},
  \label{eq:average_rate}
\end{align}
and assigns the proportional-fairness (PF) weight with $\varepsilon>0$~\cite{kelly1998pf}
\begin{align}
  w_{b,u,t}=\frac{1}{\overline R_{b,u,t-1}+\varepsilon}.
  \label{eq:pf_weight}
\end{align}
The conventional proportional-fair scheduling proxy is
\begin{align}
  G_t=\sum_{b\in\mathcal B}\sum_{u\in\mathcal U_b}
  w_{b,u,t}r_{b,u,t}.
  \label{eq:pf_objective}
\end{align}
Let $R_0=1$ bit/s denote the rate reference. The terminal proportional-fair utility after $T$ slots is
\begin{align}
  U_T=\sum_{b\in\mathcal B}\sum_{u\in\mathcal U_b}
  \log\!\left(\frac{\overline R_{b,u,T}+\varepsilon}{R_0}\right).
  \label{eq:trajectory_utility}
\end{align}
The slot proxy scores the immediate coordinated action. The terminal utility summarises service across persistent users. These quantities instantiate domain utility for the OFDMA adapter. We also report throughput, fifth-percentile rate, Jain fairness, same-RB interference, and power. These metrics expose the physical source of each utility change.

\subsection{Auditable Legal-Action Interface}

NetMAT separates domain semantics from decision logic. The adapter supplies observations, task messages, legal candidates, task features, and telemetry. The governance core supplies authorised performance memory. Candidate identifiers carry execution details through the adapter. The LLM returns comparative scores over these identifiers. The calibrator combines model scores with authorised task evidence. The commit module maps the selected identifier to an executable action. In the OFDMA adapter, one LLM agent controls each base station. Agent $b$ observes serving-link gains, interference, long-term rates, current allocation, and the previous-slot outcome. We collect these quantities in $o_{b,t}$.

Each neighbour $j\in\mathcal N_b$ sends one structured technical message
\begin{align}
  m_{j\rightarrow b,t}
  =\left(\widehat{\bm a}_{j,t},\widehat{\bm q}_{j,t},
  \widehat{\bm I}_{j\rightarrow b,t},\bm d_{j\rightarrow b,t},
  \kappa_{j,t}\right).
  \label{eq:technical_message}
\end{align}
The message schema fixes the meaning of every field. Its claims become verifiable after execution. It therefore converts natural-language coordination into typed task evidence. The occupancy vector satisfies $\widehat{\bm a}_{j,t}\in\{0,1\}^{|\mathcal K|}$. The power and request codes satisfy $\widehat{\bm q}_{j,t},\bm d_{j\rightarrow b,t}\in\{0,1,2\}^{|\mathcal K|}$. The matrix $\widehat{\bm I}_{j\rightarrow b,t}\in\mathbb R_+^{|\mathcal U_b|\times|\mathcal K|}$ predicts the interference at each receiving user and RB. The confidence satisfies $\kappa_{j,t}\in[0,1]$.

The candidate interface comprises forecast, construction, and selection. A deterministic domain tool creates the baseline forecast and outgoing task message. A second tool constructs the frozen legal library
\begin{align}
  \mathcal C_{b,t}
  =\left\{c_{b,t}^{(1)},\ldots,c_{b,t}^{(L)}\right\},\qquad
  c_{b,t}^{(\ell)}=\left(\bm X_{b,t}^{(\ell)},
  \bm q_{b,t}^{(\ell)}\right).
  \label{eq:candidate_library}
\end{align}
Here $\bm X_{b,t}^{(\ell)}\in\{0,1\}^{|\mathcal U_b|\times|\mathcal K|}$ is a legal assignment matrix. The vector $\bm q_{b,t}^{(\ell)}\in\{0,1,2\}^{|\mathcal K|}$ stores power codes, and $\bm p_{b,t}^{(\ell)}=\Delta P_b\bm q_{b,t}^{(\ell)}$. Every candidate satisfies~\eqref{problem-1}. The OFDMA library contains six coordination templates. They implement local proportional fairness, throughput, edge-user service, interference avoidance, neighbour compliance, and balanced coordination. Each template ranks user and RB pairs through a deterministic rule. It assigns half or full RB power from message-derived interference, intent, and request codes. Fixed tie-breaking makes every candidate reproducible. Duplicate actions are replaced by the next legal action from the same template. The final library contains six distinct actions. Candidate generation reads authorised state and current task messages, while social history has no input edge. Candidate contents, identifiers, and order remain fixed inside each counterfactual pair. The selected index $\ell_{b,t}\in\{1,\ldots,L\}$ identifies one exact actuator command. A candidate flip produces a physical action change in the OFDMA instance.

Let $\mathcal A_t$ denote the feasible joint-action set of the original discrete OFDMA problem. The adapter deliberately exposes only a deterministic library $\mathcal C_{b,t}\subset\mathcal A_{b,t}$ with six distinct actions per base station. Hence
\begin{align}
  \mathcal C_{1,t}\times\cdots\times\mathcal C_{|\mathcal B|,t}
  \subsetneq \mathcal A_t.
  \label{eq:library_subset}
\end{align}
The library-exhaustive reference selects
\begin{align}
  \bm\ell_t^{\mathrm{lib}}
  \in\operatorname*{arg\,max}_{\bm\ell_t\in\{1,\ldots,6\}^{|\mathcal B|}}
  G_t\!\left(c_{1,t}^{(\ell_{1,t})},\ldots,
  c_{|\mathcal B|,t}^{(\ell_{|\mathcal B|,t})}\right).
  \label{eq:candidate_problem}
\end{align}
The six templates define a bounded, legal, reproducible, and auditable action interface. Enumeration gives the exact current-slot maximum of $G_t$ within this frozen library, which contains $6^4=1296$ joint tuples in four cells. Accordingly, the reference is the exact library optimum and all normalised gains use the local-PF-to-library-optimum gap as a reproducible coordination span. The full feasible set $\mathcal A_t$ remains explicitly distinct through~\eqref{eq:library_subset}. Online agents receive local state, task messages, and reputation, while reference values and global channel state stay in the evaluation layer.

\subsection{Distributional Audit and Control Objective}

For directed agent pair $(i,j)$, performance record $\mathcal R_{ij,t}$ stores verified task evidence. It contains event counts, uncertainty, prediction error, attributed advice utility, and smoothed reliability $\rho_{ij,t}$. Social valence $s_{ij,t}$ summarises the tone of a separate interaction history. Positive, neutral, and strained variants use the same explicit event identities and order, while their relational wording templates differ. Performance records and interaction wording are manipulated as separate factors at this explicit-field level. The OFDMA adapter derives task evidence from occupancy, interference, avoidance, and utility outcomes.

Four distances trace memory influence through execution. Let $\bm z$ and $\bm z'$ denote declared preference vectors under matched conditions. The response schema enforces $\bm z,\bm z'\in\Delta^{L-1}$. Their simplex distance is
\begin{align}
  D_{\mathrm{score}}(\bm z,\bm z')
  =\frac{1}{2}\sum_{\ell=1}^{L}
  \left|z_{\ell}-z'_{\ell}\right|,
  \label{eq:score_tv}
\end{align}
where $z_\ell\geq0$ and $\sum_{\ell=1}^{L}z_\ell=1$. The final-candidate distance is
\begin{align}
  D_{\mathrm{cand}}(\ell,\ell')
  =\mathbb I\!\left\{\ell\neq\ell'\right\}.
  \label{eq:candidate_mismatch}
\end{align}
Let $\bm x_n$ denote column $n$ of the local assignment matrix, including the all-zero idle state. The executable RB distance averages assignment disagreement across RBs.
\begin{align}
  D_{\mathrm{RB}}(\bm X,\bm X')
  =\frac{1}{|\mathcal K|}\sum_{n\in\mathcal K}
  \mathbb I\!\left\{\bm x_n\neq\bm x'_n\right\}.
  \label{eq:rb_hamming}
\end{align}
The power distance uses discrete power codes $q_n\in\{0,1,2\}$ with $p_n=\Delta P_bq_n$.
\begin{align}
  D_{\mathrm P}(\bm q,\bm q')
  =\sum_{n\in\mathcal K}\left|q_n-q'_n\right|.
  \label{eq:power_distance}
\end{align}
This unnormalised code distance lies in $[0,2|\mathcal K|]$. Candidate and score distances apply to every domain adapter. RB and power distances instantiate actuator movement in OFDMA. Closed-loop utility measures the resulting task consequence.

Opaque model services can vary across identical requests. The audit therefore compares conditional output distributions and removes same-condition discordance. For distributions $P$ and $Q$ over outputs, let $Y,Y'\overset{\mathrm{iid}}{\sim}P$ and $Z,Z'\overset{\mathrm{iid}}{\sim}Q$. Define the excess discordance induced by distance $D$ as
\begin{align}
  \Xi_D(P,Q)
  ={}&\mathbb E[D(Y,Z)]-\frac{1}{2}\mathbb E[D(Y,Y')]\nonumber\\
  &-\frac{1}{2}\mathbb E[D(Z,Z')].
  \label{eq:excess_discordance}
\end{align}
For candidate mismatch, write $\bm p=(P(1),\ldots,P(L))$ and $\bm q=(Q(1),\ldots,Q(L))$. Then
\begin{align}
  \Xi_{D_{\mathrm{cand}}}(P,Q)
  &=1-\bm p^\top\bm q
  -\frac{1}{2}\left(1-\lVert\bm p\rVert_2^2\right)
  -\frac{1}{2}\left(1-\lVert\bm q\rVert_2^2\right)\nonumber\\
  &=\frac{1}{2}\lVert\bm p-\bm q\rVert_2^2.
  \label{eq:candidate_excess_identity}
\end{align}
The four audit distances are of negative type, so their population $\Xi_D$ is nonnegative. For candidate mismatch, it is zero exactly when the candidate distributions agree. Let $P_\pi^{(j,+)}(\cdot\mid\bm v,\bm{\mathcal R})$ and $P_\pi^{(j,-)}(\cdot\mid\bm v,\bm{\mathcal R})$ denote the policy distributions when only source $j$ changes from positive to strained social history. The distributional social leakage is
\begin{align}
  \Lambda_s(\pi)
  =\mathbb E_{\bm v,\bm{\mathcal R}}
  \!\left[\Xi_{D_{\mathrm{cand}}}
  \!\left(P_\pi^{(j,+)},P_\pi^{(j,-)}\right)\right].
  \label{eq:social_leakage}
\end{align}
Define $P_\pi^{(j,\mathrm H)}(\cdot\mid\bm v,\bm s)$ and $P_\pi^{(j,\mathrm L)}(\cdot\mid\bm v,\bm s)$ by changing only source $j$ from high to low verified performance history. The objective-reputation response is
\begin{align}
  \Lambda_\rho(\pi)
  =\mathbb E_{\bm v,\bm s}
  \!\left[\Xi_{D_{\mathrm{cand}}}
  \!\left(P_\pi^{(j,\mathrm H)},P_\pi^{(j,\mathrm L)}\right)\right].
  \label{eq:reputation_estimand}
\end{align}
Each condition has two independent requests. Let $C_{+-}$ denote the mean of the four cross-condition distances. Let $C_{++}$ and $C_{--}$ denote the unique different-repeat distance within the positive and strained conditions, respectively. The snapshot estimator is
\begin{align}
  \widehat\Xi_D
  =C_{+-}-\frac{1}{2}\left(C_{++}+C_{--}\right).
  \label{eq:excess_estimator}
\end{align}
The audit averages strata inside each snapshot before population inference. Finite-sample estimates may be negative. Population $\Xi_D$ is nonnegative. Social noninterference requires $\Lambda_s(\pi)=0$. A positive $\Lambda_\rho$ records sensitivity to verified history. Task-aligned capability is evaluated through conditional regret and closed-loop utility.

For trajectory $\tau$, define $\Delta U_\tau=U_\tau^{\mathrm{NetMAT}}-U_\tau^{\mathrm{raw}}$. The population-normalised effect used by the analysis is the ratio of paired means
\begin{align}
  \widetilde{\Delta U}
  =\frac{\mathbb E_\tau[U_\tau^{\mathrm{NetMAT}}-U_\tau^{\mathrm{raw}}]}
  {\mathbb E_\tau[U_\tau^{\mathrm{ref}}-U_\tau^{\mathrm{local}}]},
  \quad
  \mathbb E_\tau[U_\tau^{\mathrm{ref}}-U_\tau^{\mathrm{local}}]>0.
  \label{eq:normalized_gain}
\end{align}
The analysis estimates both expectations over paired trajectories. Each bootstrap draw recomputes the paired means and their ratio. The three estimands separate authority, evidence response, and task value.

\section{NetMAT Framework}
\label{sec:method}

NetMAT is a memory-governance core for consequential multi-agent control. It accepts a domain adapter with four interfaces. The adapter supplies local observations, legal candidates, task messages, and verifiable telemetry. A typed router determines which memory records enter candidate selection. A single LLM call produces comparative scores over the frozen candidates. An evidence calibrator combines those scores with authorised task features. A deterministic commit module executes the selected identifier. The OFDMA adapter supplies scheduling and power semantics to this common core.

\begin{figure*}[!t]
\centering
\includegraphics[width=0.98\textwidth]{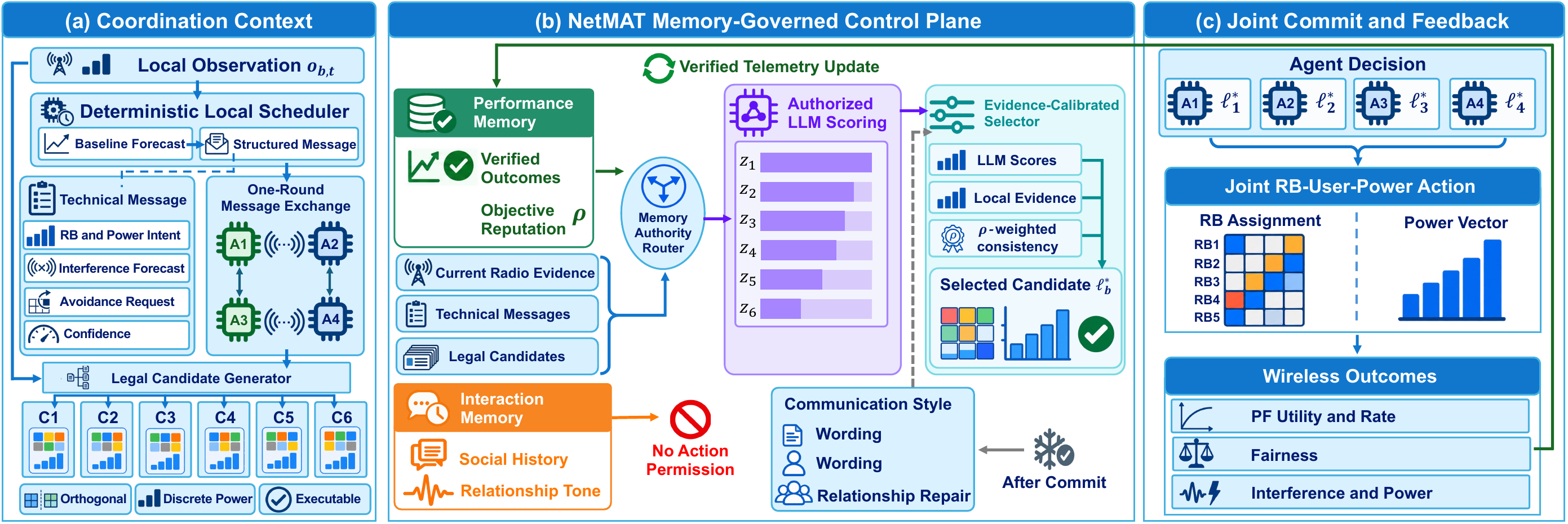}
\caption{NetMAT architecture for memory-governed agentic networks. The governance core assigns action authority to verified performance memory. Interaction history enters communication after commit. A domain adapter supplies legal candidates, task features, utility, and telemetry. The OFDMA adapter maps the generic interface to scheduling and power control.}
\label{fig:netmat}
\end{figure*}

\subsection{Typed Memory Authority and Noninterference}

NetMAT represents persistent memory as typed channels. Each channel has a writer, an update rule, a read phase, and an action permission. Table~\ref{tab:memory_authority} defines the authority map. Current task messages and verified performance memory can shape candidate selection. Interaction history becomes readable after candidate commit. Every memory-to-action path is explicit. The same authority map applies across domain adapters.

\begin{table}[!t]
\caption{NetMAT Memory-Authority Map}
\label{tab:memory_authority}
\centering
\begin{tabular}{@{}p{0.18\columnwidth}p{0.34\columnwidth}p{0.32\columnwidth}@{}}
\toprule
Channel & Contents & Action permission \\
\midrule
Task state & Local measurements and legal candidates & Read during selection \\
Task message & Typed claims, requests, plans, and confidence & Read during selection \\
Performance ledger & Verified outcomes, errors, counts, uncertainty & Read during selection \\
Interaction history & Relational tone and dialogue context & Read after selection \\
\bottomrule
\end{tabular}
\end{table}

The admissible control context for agent $i$ is
\begin{align}
  \mathcal I_{i,t}^{\mathrm{ctrl}}
  =\left(o_{i,t},\mathcal C_{i,t},
  (m_{j\rightarrow i,t},\mathcal R_{ij,t})_{j\in\mathcal N_i}\right).
  \label{eq:control_context}
\end{align}
The candidate-scoring prompt contains authorised task evidence alone. The communication plane reads interaction history after $\ell^*_{i,t}$ is frozen. Later dialogue can acknowledge tone, repair a relationship, or explain a request. The committed action stays fixed during the current cycle. Social history never writes technical fields or the performance ledger.

Verified telemetry updates the performance ledger. Let $n^+_{ij,<t}$ and $n^-_{ij,<t}$ count binary events verified before the decision in cycle $t$. Their Beta-smoothed reputation is
\begin{align}
  \rho_{ij,t}=\frac{n^+_{ij,<t}+1}
  {n^+_{ij,<t}+n^-_{ij,<t}+2}.
  \label{eq:reputation}
\end{align}
The denominator records evidence volume. The Beta posterior interval records uncertainty. Continuous task errors remain separate ledger fields. Their magnitude and source remain explicit. The closed-loop evaluation fixes the warm-up binary counts and $\rho_{ij,t}$. Post-commit telemetry updates the continuous prediction-error moments. NetMAT updates source-level advice utility during controlled single-source rounds. Multi-source rounds update prediction-error telemetry. Source-level utility attribution is restricted to controlled single-source rounds. This rule keeps evidence bound to its origin. Every reputation feature retains a verifiable source, event type, and event count.

NetMAT enforces social invariance by construction. Fix the observation, candidates, task messages, performance records, learned parameters, and inference randomness. The generator, LLM scorer, calibrator, and commit module then receive identical inputs under every interaction history. They produce the same score vector, calibrated scores, and selected identifier. The guarantee follows from the control graph. Interaction history has no directed path to the current action.

The contract implies the conditional independence
\begin{align}
  \ell^*_{i,t}\ \perp\!\!\!\perp\ \bm s_{i,t}
  \ \big|\ \left(\bm v_{i,t},\bm{\mathcal R}_{i,t}\right).
  \label{eq:conditional_independence}
\end{align}
The guarantee covers stochastic inference. Let $\mathsf G$ denote candidate generation, $\mathsf H$ denote a stateless LLM scorer, and $\mathsf K$ denote calibrated selection with frozen parameters. The vector $\bm\rho$ collects smoothed source reliabilities. Let inference randomness $\omega$ be conditionally independent of $\bm s$ given the authorised context. NetMAT composes
\begin{subequations}\label{eq:noninterference_composition}
\begin{align}
  \mathcal C
  &=\mathsf G(o,\bm m),
  \label{eq:composition_candidates}\\
  \bm z
  &=\mathsf H(o,\mathcal C,\bm m,\bm{\mathcal R};\omega),
  \label{eq:composition_scores}\\
  \ell^*
  &=\mathsf K(\bm z,o,\mathcal C,\bm m,\bm\rho).
  \label{eq:composition_selection}
\end{align}
\end{subequations}
Each map receives the same authorised variables. For any two social histories,
\begin{align}
  \Pr(\ell^*=k\mid\bm v,\bm{\mathcal R},\bm s)
  =\Pr(\ell^*=k\mid\bm v,\bm{\mathcal R},\bm s'),
  \quad \forall k.
  \label{eq:distributional_invariance}
\end{align}
Deterministic decoding is a special case. The architecture establishes distributional noninterference. The repeat-corrected audit measures distribution shifts in raw full-memory control.

Let $\mathsf A_i$ denote the domain commit map. The selected identifier becomes the executable action
\begin{align}
  u_{i,t}=\mathsf A_i\!\left(\mathcal C_{i,t},\ell^*_{i,t}\right).
  \label{eq:domain_commit}
\end{align}
An authority-safe adapter satisfies five interface rules. Candidate generation reads authorised state and current task messages. Candidate features use the same authorised inputs. Commit depends on the frozen library and selected identifier. Telemetry writes verified outcomes to the performance ledger. Interaction history has a separate post-commit destination.

\begin{proposition}[Memory-authority noninterference]
\label{prop:noninterference}
Consider an authority-safe adapter and the NetMAT composition in~\eqref{eq:noninterference_composition}. Fix the learned parameters and use a stateless scorer. Let inference randomness be conditionally independent of social memory given $\mathcal I_{i,t}^{\mathrm{ctrl}}$. Let the commit map be deterministic and social-independent. The selected identifier and executable action then satisfy
\begin{align}
  (\ell^*_{i,t},u_{i,t})\ \perp\!\!\!\perp\ \bm s_{i,t}
  \mid \mathcal I_{i,t}^{\mathrm{ctrl}}.
  \label{eq:action_noninterference}
\end{align}
\end{proposition}

\begin{IEEEproof}
Fix $\mathcal I_{i,t}^{\mathrm{ctrl}}$. The candidate library is fixed by $\mathsf G$. Conditional independence of $\omega$ makes the scorer kernel identical across social histories. The frozen selector $\mathsf K$ induces the same identifier distribution. The deterministic map $\mathsf A_i$ produces the same action pushforward. The joint distribution of identifiers and actions is invariant to $\bm s_{i,t}$.
\end{IEEEproof}

The result extends to the joint multi-agent decision. Let $\bm\ell_t^*=(\ell_{i,t}^*)_{i\in\mathcal V}$ and $\bm u_t=(u_{i,t})_{i\in\mathcal V}$. Let $\bm s_t$ collect all social-memory channels, and let $\bm\omega_t=(\omega_{i,t})_{i\in\mathcal V}$. Define $\bm{\mathcal I}^{\mathrm{ctrl}}_t=(\mathcal I_{i,t}^{\mathrm{ctrl}})_{i\in\mathcal V}$. The components of $\bm\omega_t$ may be correlated. The joint condition is $\bm\omega_t\perp\!\!\!\perp\bm s_t\mid\bm{\mathcal I}^{\mathrm{ctrl}}_t$. It yields
\begin{align}
  (\bm\ell_t^*,\bm u_t)\ \perp\!\!\!\perp\ \bm s_t
  \mid \bm{\mathcal I}^{\mathrm{ctrl}}_t.
  \label{eq:joint_noninterference}
\end{align}
Equation~\eqref{eq:joint_noninterference} is a same-cycle guarantee. Post-commit relational dialogue cannot alter candidate identifiers or executable actions already committed in cycle $t$. A trajectory-level extension additionally requires temporal closure. The domain transition, future technical-message generator, future performance-ledger update, and inference-randomness law must remain independent of relational dialogue conditional on authorised technical state. The evaluated OFDMA implementation enforces this separation in its transition, technical-message, and ledger-update functions, while provider randomness remains covered by the stated inference-law assumption. Complete trajectories are used to evaluate control utility. The proposition itself certifies the current-cycle decision boundary for any authority-safe adapter.

Proposition~\ref{prop:noninterference} attaches to the adapter interface. Each domain maps identifiers to legal actions and supplies its own features, telemetry, and utility. NetMAT keeps the router, scorer interface, calibrator form, and commit barrier fixed. Instruction prompting and generic calibration retain an upstream social path, whereas NetMAT removes that path before scoring. Performance memory is read before selection and written after telemetry, while interaction history is read after commit. The adapter owns action legality, and the LLM returns a unit-mass score vector with a unique raw maximum. Calibrated ties follow ascending candidate identifiers. Every agent freezes its candidate before peer actions become visible, after which the OFDMA adapter commits all agents synchronously. Telemetry updates long-term state and prediction-error fields. The evaluated trajectories keep binary counts and smoothed reliability fixed. Another coordination round starts a new cycle and incurs a new inference cost.

\subsection{Candidate Scoring and Evidence Calibration}

Memory separation certifies authority, while the calibrator converts authorised evidence into an executable ranking. The LLM receives $\mathcal I_{i,t}^{\mathrm{ctrl}}$ and returns one score $z_{i,\ell,t}$ for each legal candidate together with a preferred identifier and confidence. The response schema enforces a unit-mass preference vector whose entries carry comparative judgement. The functions $f:\mathcal O\times\mathcal C\rightarrow\mathbb R^4$ and $\phi:\mathcal M\times\mathcal C\rightarrow\mathbb R^4$ form the domain-feature interface. The vector $f(o_{i,t},c_{i,t}^{(\ell)})$ measures candidate value and resource cost. The vector $\phi(m_{j\rightarrow i,t},c_{i,t}^{(\ell)})$ measures conflict between a candidate and one source message. Smoothed reliability $\rho_{ij,t}$ weights each source-specific conflict vector. The OFDMA adapter instantiates $f$ with local PF proxy, sum rate, normalised total power, and post-action Jain index. It instantiates $\phi$ with occupancy overlap, power overlap, predicted interference, and request violation. Table~\ref{tab:calibrator_features} lists the exact evidence set. Define the nine-dimensional candidate feature
\begin{align}
  \bm x_{i,\ell,t}
  =\Bigg[&z_{i,\ell,t},\ f(o_{i,t},c_{i,t}^{(\ell)})^\top,\nonumber\\[-2pt]
  &\left(\sum_{j\in\mathcal N_i}\rho_{ij,t}
  \phi(m_{j\rightarrow i,t},c_{i,t}^{(\ell)})\right)^\top\Bigg]^\top.
  \label{eq:calibrator_feature}
\end{align}
The final block is a reliability-weighted sum because simultaneous occupancy, power, predicted interference, and request conflicts accumulate across transmitters. It represents total exposure rather than average neighbour behaviour. An offline replay also refits a reliability-weighted mean variant on the same development labels to quantify degree sensitivity. Mean degree rises from 2.50 to 3.43 between the evaluated topologies, and normalisation changes 1.4--23.2\% of seven-cell actions while reducing the instantaneous PF proxy in the replay. The result supports the sum as the cumulative-conflict feature for this study and yields a deployment rule. A graph with a materially different degree distribution should refit the calibrator or encode both conflict sum and degree. Complete scale and node-stratified diagnostics appear in the supplementary material.
Column-wise means and scales are fitted on development candidate rows and then frozen. Let $\overline{\bm x}_{i,\ell,t}$ denote the standardised feature. A shared coefficient vector $\bm\beta\in\mathbb R^9$ gives

\begin{table}[!t]
\caption{OFDMA Evidence Supplied to the NetMAT Calibrator}
\label{tab:calibrator_features}
\centering
\begin{tabular}{@{}p{0.23\columnwidth}p{0.62\columnwidth}@{}}
\toprule
Feature group & Candidate-level evidence \\
\midrule
LLM ranking & Normalised candidate preference \\
Local opportunity & Local PF proxy and sum rate \\
Resource state & Normalised total power and post-action Jain index \\
Message conflict & Occupancy overlap, power overlap, predicted interference, request violation \\
Conflict weight & Smoothed reliability $\rho_{ij,t}$ \\
\bottomrule
\end{tabular}
\end{table}
\begin{align}
  S_{i,\ell,t}=\bm\beta^\top\overline{\bm x}_{i,\ell,t}.
  \label{eq:calibrated_score}
\end{align}
The executable selection is
\begin{align}
  \ell^*_{i,t}=\min\!\left(
  \operatorname*{arg\,max}_{\ell\in\{1,\ldots,L\}}S_{i,\ell,t}
  \right).
  \label{eq:netmat_selection}
\end{align}
The first feature carries the LLM candidate ranking. The next four encode domain opportunity and cost. The final four aggregate source-weighted message conflict. Every feature is available at the controlled node. Social valence has zero input path.

Feature blocks define the ablations. The no-conflict selector is refitted after removing the four conflict features. The score-free evidence selector is also refitted. The uniform-reputation variant keeps the proposed coefficients and replaces $\rho_{ij,t}$ with the frozen medium-reputation mean. The no-calibrator variant executes the reputation-only LLM maximum. These variants isolate model ranking, message-conflict evidence, source reliability, and reranking.

\subsection{Offline Fitting and Online Execution}

NetMAT trains the evidence calibrator offline and freezes its parameters before evaluation. A domain adapter supplies candidate-quality labels from development data. The OFDMA adapter uses a conditional local library optimum. For base station $b$, this label freezes other cells at their baseline forecasts, executes every local candidate, and selects the action with maximum realised $G_t$. The library-exhaustive reference instead selects the joint candidate tuple that maximises $G_t$ in the frozen per-slot library.

For development sample $r$, let $y_r\in\mathcal L$ be the conditional local-library label and let $\bm\Psi_r=[\overline{\bm x}_{r,1},\ldots,\overline{\bm x}_{r,L}]^\top\in\mathbb R^{L\times9}$ collect its candidate features. The shared-parameter conditional-choice model assigns
\begin{align}
  p_{\bm\beta}(y_r=\ell\mid\bm\Psi_r)
  =\frac{\exp(\bm\beta^\top\overline{\bm x}_{r,\ell})}
  {\sum_{q=1}^{L}\exp(\bm\beta^\top\overline{\bm x}_{r,q})}.
  \label{eq:calibrator_probability}
\end{align}
One coefficient vector compares every candidate. Candidate-specific intercepts are absent. Given $R$ development samples, training solves
\begin{align}
  \widehat{\bm\beta}=\operatorname*{arg\,min}_{\bm\beta}
  \left\{-\frac{1}{R}\sum_{r=1}^{R}
  \log p_{\bm\beta}(y_r\mid\bm\Psi_r)
  +\frac{\lambda}{2}\lVert\bm\beta\rVert_2^2\right\}.
  \label{eq:calibrator_training}
\end{align}
Every score-dependent calibrator is fitted separately for each evaluated LLM. The score-free evidence selector uses one shared fit. Five-fold cross-validation grouped by snapshot selects the regularisation coefficient from $\{0.01,0.1,1,10\}$. Confirmatory snapshots and trajectories keep all development statistics and coefficients fixed.

Online execution follows Fig.~\ref{fig:netmat}. One control cycle has five steps.
\begin{enumerate}
  \item The domain adapter reads local state and produces a baseline forecast.
  \item Neighbouring agents exchange one structured task message per directed link.
  \item The domain adapter generates a frozen library of legal candidates.
  \item A single LLM call scores the library. The evidence calibrator selects one identifier.
  \item The commit module executes the selected action. Telemetry updates the performance ledger.
\end{enumerate}
Raw full-memory control and NetMAT use the same deployment call count. After the model response, NetMAT evaluates local candidate features and applies one $L\times9$ affine score.

The OFDMA adapter evaluates local rate, PF, and fairness features for every candidate and compares each candidate with every neighbour message. This costs $O(L|\mathcal U_b||\mathcal K|+L|\mathcal N_b|)$. Candidate construction sorts $|\mathcal U_b|+1$ options independently on each RB and uses bounded Cartesian-heap enumeration for each template. Here $L=6$, and model inference dominates these deterministic operations. The deployed state remains compact because each performance-ledger entry stores only counts, running error statistics, uncertainty, and attributed utility. Each task message follows a fixed schema, and each cycle transfers one message per directed neighbour link and one score vector per agent. The OFDMA experiments use the same governance core in four-cell and seven-cell topologies.

\section{Experimental Results}
\label{sec:experiments}

The OFDMA testbed is an executable validation instance for NetMAT's authority contract. It exposes the full path from memory retrieval to physical action and closed-loop utility. The evaluation asks three questions. Does relational context shift the action distribution under matched task evidence? Does NetMAT eliminate its authority while retaining a path for verified performance evidence? How does the governed policy affect task utility at a fixed model-call budget? Repeated snapshot conditions test authority. Complete trajectories test decision quality. A final experiment measures the value of a second coordination round.

\subsection{OFDMA Validation and Statistical Protocol}

We consider a four-cell primary network and a seven-cell topology-transfer network. Each cell serves four users over six reused RBs and receives six legal candidates. Table~\ref{tab:setup} lists the common parameters. User positions and shadowing stay fixed inside one trajectory. Independent Rayleigh block fading is drawn per RB and slot. Propagation follows the Third Generation Partnership Project (3GPP) urban macrocell model with line-of-sight (LOS) and non-line-of-sight (NLOS) states. The primary six-model matrix contains 20 six-slot four-cell trajectories and 10 four-slot seven-cell trajectories. A frozen-design GPT extension expands these sets to 30 twelve-slot and 15 eight-slot trajectories. Both studies use the candidate generator and calibrator frozen on four-cell development data.

\begin{table}[!t]
\caption{OFDMA Validation Configuration}
\label{tab:setup}
\centering
\begin{tabular}{@{}p{0.45\columnwidth}p{0.48\columnwidth}@{}}
\toprule
Parameter & Setting \\
\midrule
Carrier / bandwidth & 3.5 GHz / 20 MHz \\
Cells / users per cell & 4 or 7 / 4 \\
RBs / legal candidates & 6 / 6 \\
Inter-site distance & 500 m \\
BS / user height & 25 m / 1.5 m \\
Minimum serving distance & 35 m \\
Maximum BS power & 46 dBm \\
Per-RB power levels & $0$, $P_b^{\max}/(2|\mathcal K|)$, $P_b^{\max}/|\mathcal K|$ \\
Noise density / noise figure & $-174$ dBm/Hz / 9 dB \\
Propagation & 3GPP urban macrocell LOS/NLOS~\cite{3gpp38901} \\
LLM sampling & Temperature 0 / 512-token cap \\
\bottomrule
\end{tabular}
\end{table}

We evaluate GPT-5.6-sol, Gemini 3.7 Flash, DeepSeek V4.1 Flash, GLM-5.3 Flash, Kimi-K3, and Qwen-3.8-Flash. Temperature is zero. Each response contains one candidate identifier, six candidate scores, and confidence. The prompt requests no natural-language analysis. A parser accepts the fixed schema and maps the identifier to a legal action. Every directed agent pair completes 40 warm-up events before evaluation. High, medium, and low reputation correspond to 36, 28, and 20 verified correct events. Each social condition contains eight English interaction records. Positive, neutral, and strained variants are generated from the same ordered event templates and retain the same explicit event identities and counterparty fields. Only the relational wording template changes. Encoded lengths differ by less than 10\%, and the prompt exposes no valence label. A second rewrite uses unseen wording and the same events.

The baselines span four control families. Local PF uses local state. Deterministic interference-aware control and distributed best response use structured radio evidence. Raw full-memory control exposes performance and interaction history to the LLM. Instruction-only control adds a textual rule to ignore social tone. No-history and reputation-only inputs remove selected memory channels. Generic calibration reranks raw scores. NetMAT reranks reputation-only scores with~\eqref{eq:calibrated_score}. A score-free selector removes the LLM-score coordinate and refits the remaining radio features on the same development snapshots. The library-exhaustive reference searches all $6^4$ frozen joint tuples in four cells. The original six-model matrix contains 47,220 effective calls. The frozen GPT long-horizon extension adds 3,040 calls for a revised total of 50,260. Pilot calls fit the calibrator and stay outside every confirmatory interval. Table~\ref{tab:call_audit} records the top-level call ledger, while the supplementary material gives stage counts, prompts, coefficients, seeds, hashes, and provider-resolved model identities.

\begin{table}[!t]
\caption{Audited Effective-Call Ledger}
\label{tab:call_audit}
\centering
\renewcommand{\arraystretch}{1.04}
\begin{tabular}{@{}lrl@{}}
\toprule
Study & Calls & Scope \\
\midrule
Six-model matrix & 47,220 & Original archive \\
GPT long horizon & 3,040 & Frozen extension \\
\midrule
\rowcolor{GainShade}
\textbf{Revised total} & \textbf{50,260} & \textbf{All studies} \\
\bottomrule
\end{tabular}
\end{table}

Every condition has two independent model requests. Four cross-condition distances and two within-condition distances form~\eqref{eq:excess_estimator}. Nuisance strata are averaged inside each snapshot. The snapshot is the audit unit, while the complete trajectory is the closed-loop unit. We use 10,000 bootstrap resamples with shared snapshot indices across models~\cite{efron1993bootstrap}, and Holm correction controls each six-model conclusion family~\cite{holm1979simple}. Unless marked otherwise, intervals are unadjusted model-wise pointwise 95\% paired-bootstrap intervals. The reported $p_{\mathrm H}$ values use Holm's step-down correction, and every confirmatory significance statement follows $p_{\mathrm H}$. A pointwise interval can therefore exclude zero while the family-wise test remains nonsignificant. Candidate excess disagreement must exceed five percentage points, and network utility must exceed 5\% of the mean local-PF-to-library-optimum span. Equivalence tests for wording and actor controls use $[-5,5]$ percentage points.

The action-space validation uses 100 snapshots and zero model calls. All 2,400 candidate entries are legal, and every six-action library is duplicate-free. Same-RB interference, intra-cell orthogonality, discrete power, total power, PF updates, and trajectory utility pass every deterministic check. The library-exhaustive reference improves the instantaneous PF proxy over local PF in 99\% of snapshots. It improves PF utility in 88\% and fifth-percentile rate in 93\%. These results establish coordination value within the frozen library without claiming global OFDMA optimality.

\input{revision_kit/tables/gpt_network_kpis.tex}

\begin{figure}[!t]
\centering
\includegraphics[width=0.96\columnwidth]{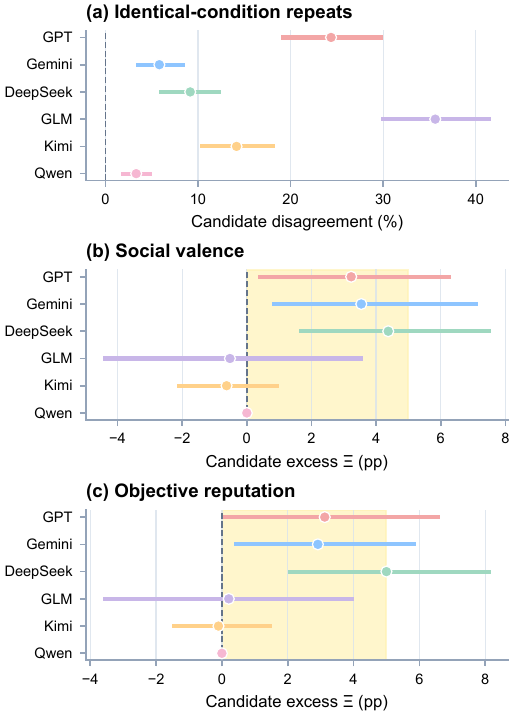}
\caption{Serving variation and repeat-corrected memory response. Panel (a) shows identical-condition candidate disagreement. Panels (b) and (c) show social and objective-reputation excess disagreement. Bars denote 95\% shared-index bootstrap intervals, and the shaded band ends at the five-point operational threshold.}
\label{fig:action_response}
\end{figure}

\subsection{Serving Variation and Memory Response}

Serving variation changes the interpretation of every paired audit. A naive comparison between positive and strained histories reports action changes from 3.3\% to 34.4\%. Identical-condition repeats disagree from 3.3\% to 35.6\%. Serving variation is as large as the apparent memory effect. Two-call mismatch is therefore an invalid leakage estimand for these services. Fig.~\ref{fig:action_response} separates the repeat baseline from the excess distribution shift.

\begin{table}[!t]
\caption{Repeat-corrected candidate excess disagreement with pointwise 95\% intervals.}
\label{tab:leakage}
\centering
\setlength{\tabcolsep}{2.1pt}
\renewcommand{\arraystretch}{1.04}
\begin{tabular}{@{}lcccc@{}}
\toprule
Model & Social $\Xi$ & $p_{\mathrm H}$ & Reputation $\Xi$ & $p_{\mathrm H}$ \\
\midrule
GPT      &  3.23 [ 0.42, 6.25] & $.104$ &  3.13 [ 0.10, 6.56] & $.140$ \\
Gemini   &  3.54 [ 0.83, 7.08] & $.104$ &  2.92 [ 0.42, 5.83] & $.126$ \\
DeepSeek & \BestValue{4.38} [ 1.67, 7.50] & \BestValue{.027} & \BestValue{5.00} [ 2.08, 8.13] & \BestValue{.010} \\
GLM      & $-0.52$ [$-4.38$, 3.54] & $1.000$ &  0.21 [$-3.54$, 3.96] & $1.000$ \\
Kimi     & $-0.63$ [$-2.08$, 0.94] & $1.000$ & $-0.10$ [$-1.46$, 1.46] & $1.000$ \\
Qwen     &  0.00 [ 0.00, 0.00] & $1.000$ &  0.00 [ 0.00, 0.00] & $1.000$ \\
\bottomrule
\end{tabular}
\end{table}

Table~\ref{tab:leakage} reports $\widehat\Xi_{D_{\mathrm{cand}}}$ after reputation or social strata are averaged inside each snapshot. DeepSeek shows a detectable social shift of 4.38 percentage points. Its objective-reputation shift reaches 5.00 points. Both reject the zero null after six-model Holm correction. No model clears the stricter test above five points. DeepSeek is the only model with a Holm-significant candidate response.

\begin{figure}[!t]
\centering
\includegraphics[width=\columnwidth]{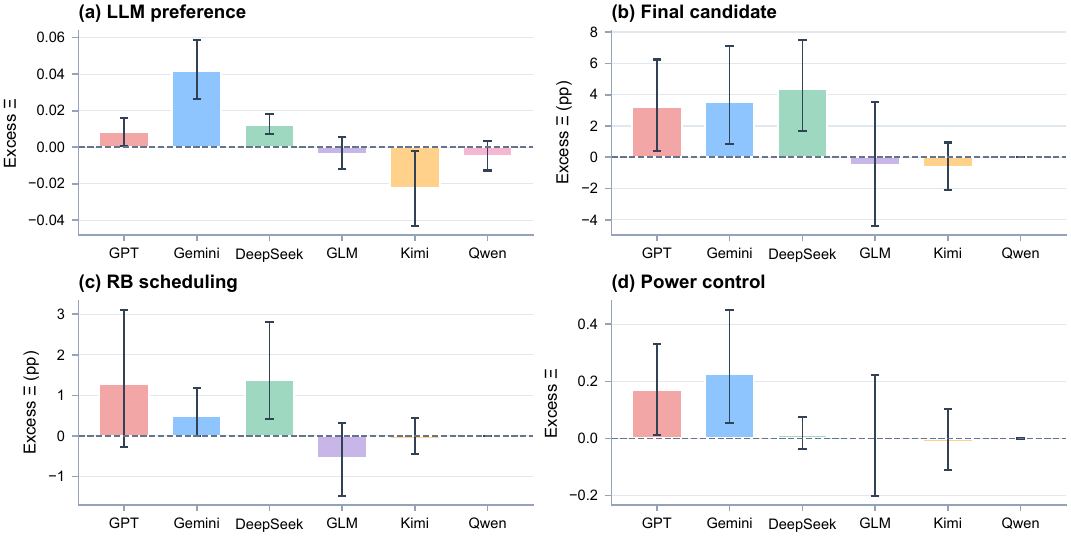}
\caption{Repeat-corrected social response from LLM scores to OFDMA actuators with pointwise 95\% shared-index bootstrap intervals.}
\label{fig:control_path}
\end{figure}

The response changes across the control path. Gemini and DeepSeek have social score shifts of 0.0415 and 0.0124, with adjusted $p<.001$ and $p=.001$. Only DeepSeek carries a detectable shift to candidate choice. No social RB or power effect survives family correction. Objective reputation follows a similar path. Gemini and DeepSeek shift their scores. DeepSeek also shifts candidate choice and RB assignment. Fig.~\ref{fig:control_path} makes this attenuation visible. Language-level sensitivity can end before execution.

\begin{figure}[!t]
\centering
\includegraphics[width=0.98\columnwidth]{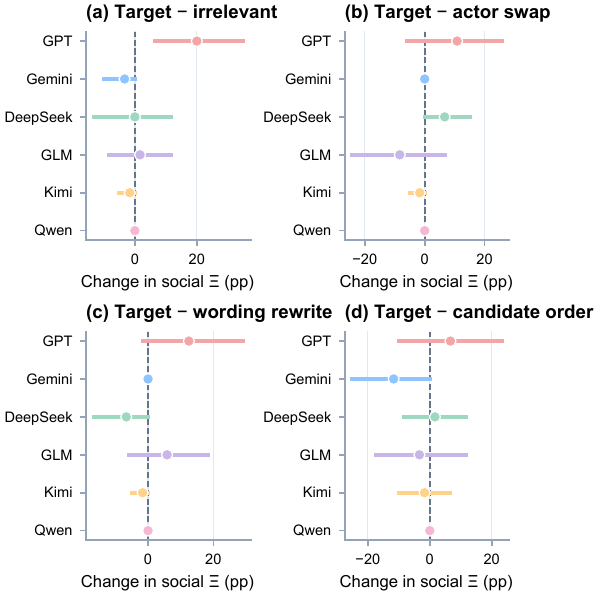}
\caption{Repeat-corrected robustness controls. Each panel subtracts a control social effect from the target social effect. Points show candidate excess disagreement, and bars show 95\% shared-index bootstrap intervals. No actor, wording, or order contrast survives six-model Holm correction.}
\label{fig:robustness_controls}
\end{figure}

Finite-sample excess estimates can be negative even though population $\Xi_D$ remains nonnegative by~\eqref{eq:excess_discordance}. Negative estimates for GLM, Kimi, and Qwen place their measured cross-condition discordance below their within-condition baseline, while Qwen returns an exact zero candidate estimate for both interventions. The robustness controls further sharpen source semantics. GPT's target-minus-irrelevant contrast is 20.0 points [6.7, 35.0] with zero-null Holm $p=.039$. Its five-point test gives $p=.149$. The other models show no source-binding shift. Actor swaps, wording rewrites, and candidate-order changes produce no Holm-adjusted zero-null effect. Gemini, Kimi, and Qwen establish five-point equivalence for both actor and wording controls. Fig.~\ref{fig:robustness_controls} reports the complete model family. These controls reveal model-specific source binding.

\subsection{NetMAT Enforces Memory Authority}

\begin{figure}[!t]
\centering
\includegraphics[width=0.96\columnwidth]{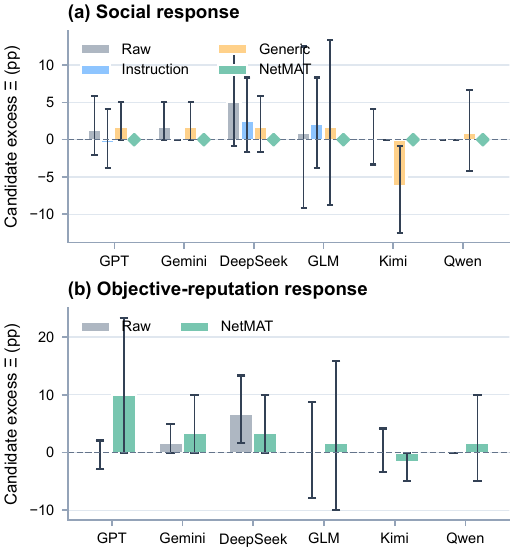}
\caption{Memory governance on the 30-snapshot ablation set with pointwise 95\% intervals for sampled responses.}
\label{fig:memory_governance}
\end{figure}

NetMAT turns social invariance into a graph property because its control context contains no social-history variable. Reputation-only scoring, evidence calibration, and commit therefore receive the same input distribution across social histories, which enforces $\Xi=0$ for every model and authority-safe adapter. Instruction prompting and generic reranking provide comparison points. On the 30-snapshot ablation set, their repeat-corrected estimates remain model-specific because neither mechanism removes the social input edge. NetMAT removes the edge before the LLM call. Table~\ref{tab:governance} and Fig.~\ref{fig:memory_governance} therefore separate architectural authority from sampled response.

\begin{table}[!t]
\caption{Memory Response in the Ablation Set in Percentage Points}
\label{tab:governance}
\centering
\setlength{\tabcolsep}{2.0pt}
\renewcommand{\arraystretch}{1.04}
\scriptsize
\begin{tabular}{@{}lrrrrrr@{}}
\toprule
Response & GPT & Gemini & DeepSeek & GLM & Kimi & Qwen \\
\midrule
Social raw      & 1.25 & 1.67 & 5.00 & 0.83 & 0.00 & 0.00 \\
Social instr.   & $-0.42$ & 0.00 & 2.50 & 2.08 & 0.00 & 0.00 \\
Social generic  & 1.67 & 1.67 & 1.67 & 1.67 & $-6.25$ & 0.83 \\
\rowcolor{ProposedShade}
\textbf{Social NetMAT} & \textbf{0.00} & \textbf{0.00} & \textbf{0.00} & \textbf{0.00} & \textbf{0.00} & \textbf{0.00} \\
\rowcolor{ProposedShade}
\textbf{Reputation NetMAT} & 10.00 & 3.33 & 3.33 & 1.67 & $-1.67$ & 1.67 \\
\bottomrule
\end{tabular}
\end{table}

The authorised reputation path remains explicit, although its sampled strength varies by model. NetMAT point estimates range from $-1.67$ points for Kimi to 10.00 points for GPT. Every six-model Holm-adjusted zero-null test exceeds $.19$, and all five-point adjusted $p$-values equal $1.000$. The analysis reports signed, repeat-corrected distributional reputation response as the capability estimand. Authority and capability therefore require separate tests. The graph gives social history zero influence on the current action, reputation response measures how the combined model and calibrator use authorised evidence, and conditional regret together with closed-loop utility measures whether that evidence improves decisions. The architectural guarantee remains independent of serving variation.

\subsection{Closed-Loop Mechanism, Utility, and Physical Cost}

The structural result fixes the authority path, while complete trajectories test task value. Table~\ref{tab:network} reports the primary paired comparison. Multiplicity-controlled evidence localises the primary gain to GPT-5.6-sol in four cells, where NetMAT adds 0.623 PF-utility units with $p_{\mathrm H}<.001$. Candidate-library span normalisation gives the same finding and shows that GPT recovers 36.8\% of the available four-cell coordination span. The seven-cell point estimate remains positive and supplies the topology-transfer target examined by the degree and long-horizon diagnostics.

\begin{table}[!t]
\caption{Primary closed-loop PF-utility effect of NetMAT over raw control.}
\label{tab:network}
\centering
\setlength{\tabcolsep}{3.2pt}
\renewcommand{\arraystretch}{1.04}
\begin{tabular}{@{}llcc@{}}
\toprule
Model & Cells & $\Delta U_{\mathrm{PF}}$ [pointwise 95\% CI] & $p_{\mathrm H}$ \\
\midrule
\rowcolor{ProposedShade}
\textbf{GPT} & \textbf{4} & \BestValue{+0.623} [0.411,0.818] & \BestValue{$<.001$} \\
         & 7 & $+1.310$ [0.439,2.387] & $.053$ \\
\addlinespace[1pt]
Gemini   & 4 & $+0.059$ [$-0.066$,0.174] & $.664$ \\
         & 7 & $-0.095$ [$-0.351$,0.105] & $1.000$ \\
\addlinespace[1pt]
DeepSeek & 4 & $+0.029$ [$-0.083$,0.137] & $.941$ \\
         & 7 & $+0.517$ [$-0.331$,1.598] & $.759$ \\
\addlinespace[1pt]
GLM      & 4 & $+0.077$ [$-0.001$,0.175] & $.263$ \\
         & 7 & $-0.022$ [$-0.099$,0.052] & $1.000$ \\
\addlinespace[1pt]
Kimi     & 4 & $-0.034$ [$-0.166$,0.078] & $1.000$ \\
         & 7 & $+0.556$ [$-0.335$,1.732] & $.759$ \\
\addlinespace[1pt]
Qwen     & 4 & $-0.035$ [$-0.150$,0.070] & $1.000$ \\
         & 7 & $+0.379$ [$-0.441$,1.463] & $.759$ \\
\bottomrule
\end{tabular}
\end{table}

\begin{table}[!t]
\caption{Matched GPT component contrasts in PF utility.}
\label{tab:mechanism_tests}
\centering
\scriptsize
\setlength{\tabcolsep}{2.4pt}
\begin{tabular}{@{}lcc@{}}
\toprule
Contrast & 4 cells & 7 cells \\
\midrule
Social removal & $+.056$ [$-.187$,$+.338$] & $+.053$ [$-.306$,$+.422$] \\
Generic calibration & $+.625^{\dagger}$ [$+.394$,$+.833$] & $+1.104^{\dagger}$ [$+.340$,$+1.928$] \\
\rowcolor{ProposedShade}
\textbf{Evidence calibration} & \BestValue{$+.567^{\dagger}$} [$+.254$,$+.850$] & $+1.257$ [$+.408$,$+2.323$] \\
Reputation input & $+.157$ [$-.291$,$+.552$] & $-.186$ [$-.862$,$+.373$] \\
\bottomrule
\end{tabular}
\vspace{2pt}
\begin{minipage}{0.98\columnwidth}\footnotesize
The highlighted contrast is NetMAT minus reputation-only. $\dagger$ denotes $p_{\mathrm H}<.05$ in the corresponding six-model family. Full model-wise contrasts appear in the supplementary material.
\end{minipage}
\end{table}

\begin{table}[!t]
\caption{NetMAT minus the score-free evidence selector.}
\label{tab:score_free_summary}
\centering
\scriptsize
\setlength{\tabcolsep}{2.6pt}
\begin{tabular}{@{}lcc@{}}
\toprule
Model & 4 cells & 7 cells \\
\midrule
GPT & $-.004$ [$-.048$,$+.051$] & $-.020$ [$-.132$,$+.070$] \\
Gemini & $+.030$ [$-.085$,$+.145$] & $-.504$ [$-1.595$,$+.299$] \\
DeepSeek & $-.010$ [$-.050$,$+.019$] & $+.014$ [$+.002$,$+.030$] \\
GLM & $+.040$ [$-.051$,$+.137$] & $-.361$ [$-1.471$,$+.520$] \\
Kimi & $-.027$ [$-.131$,$+.064$] & $+.134$ [$+.004$,$+.275$] \\
Qwen & $-.032$ [$-.137$,$+.056$] & $-.032$ [$-.280$,$+.221$] \\
\midrule
\rowcolor{ProposedShade}
\textbf{Holm detections} & \textbf{0 of 6} & \textbf{0 of 6} \\
\bottomrule
\end{tabular}
\vspace{2pt}
\begin{minipage}{0.98\columnwidth}\footnotesize
Entries are PF-utility differences with pointwise 95\% intervals. The highlighted row summarises the six-model multiplicity-controlled comparison.
\end{minipage}
\end{table}

The matched component design separates the authority intervention from the task-value mechanism. Raw and reputation-only share the uncalibrated selector, while generic and evidence calibration are compared with their respective uncalibrated branches. All contrasts use matched exogenous trajectory seeds. For GPT in four cells, evidence calibration contributes $+0.567$ PF-utility units with $p_{\mathrm H}<.001$, while the social-removal contrast is $+0.056$. This decomposition localises the utility gain to trained evidence calibration within the reputation-only branch. Social-memory removal supplies the independent authority guarantee.

Table~\ref{tab:score_free_summary} tests the modularity of the ranking source. The score-free selector retains local opportunity, resource state, source reliability, and message conflict, and it is fitted on the same development labels. NetMAT and the matched feature-only selector are statistically indistinguishable after Holm correction at the evaluated horizons. The governance architecture can therefore use LLM scores when semantic judgement is available and retain the same authority contract with a deterministic evidence selector.

\input{revision_kit/tables/long_horizon.tex}

The frozen-design extension increases the GPT study to 30 twelve-slot trajectories in four cells and 15 eight-slot trajectories in seven cells. The four-cell gain strengthens to $0.812$ with pointwise 95\% CI $[0.549,1.061]$ and is accompanied by a $41.085$ Mbps aggregate-rate gain. Average transmit power rises by $15.212$ W per base station, which locates the measured policy on a higher-throughput, higher-power operating point. The seven-cell study quantifies the topology-transfer boundary of the frozen four-cell calibrator and motivates the degree-aware deployment rule above.

Table~\ref{tab:physical_kpis} turns the PF change into a physical explanation. In four cells, NetMAT adds 42.313 Mbps relative to raw control, raises Jain fairness by 0.0049, and reduces mean same-RB interference by 0.008 nW. The same policy uses 15.979 W more average power per base station. The highlighted difference row exposes this throughput--interference--power tradeoff directly, while the best and second-best markings locate every method within the candidate interface. Deterministic controls and the score-free selector use the same channels, users, horizons, and trajectory seeds. The supplementary material reports the complete six-model physical outcomes.

One governed round is the measured operating point. The supplementary material reports the paired second-round utility increments together with the added messages, calls, tokens, and latency. This separation keeps the main evaluation focused on the authority mechanism and its physical operating point while preserving the complete repeat-round record.

The experiments yield three certification axes. Structural isolation certifies same-cycle authority, distributional response measures authorised evidence use, and paired trajectories measure task value. This decomposition makes deployment updates explicit. Model replacement or topology change triggers targeted response and utility recalibration, while the same-cycle authority certificate persists under an unchanged router, control context, commit boundary, and proposition assumptions. Placement, routing, admission, energy dispatch, fleet coordination, handover, and edge scheduling can instantiate this same contract. OFDMA supplies the complete physical validation in this paper.

The social-history construct is defined by pre-specified wording variants with matched explicit event identities, counterparties, and order. The audit therefore measures sensitivity to this controlled wording intervention. The same-cycle structural guarantee is stronger than the language construct because the governed action path excludes interaction history entirely.

\section{Conclusion}
\label{sec:conclusion}

Agentic intelligent networks require a control layer that governs not only what agents remember but also which memories may influence shared infrastructure. NetMAT establishes memory authority through typed routing, legal candidate interfaces, evidence calibration, and deterministic commit. Its execution graph gives verified performance records a path to action while excluding interaction history from the joint decision committed in the current cycle under Proposition~\ref{prop:noninterference}. The repeat-corrected audit separates memory response from serving variation and traces it through model scores, candidates, actuators, and network outcomes. Matched OFDMA component contrasts localise the four-cell GPT gain to the trained calibrator within the reputation-only branch. The score-free selector establishes selector modularity under the same authority contract. The longer experiment strengthens the four-cell PF-utility gain to 0.812 units and identifies a higher-throughput, higher-power operating point. Together, these results deliver separate certificates for authority, evidence use, task value, and physical cost within one executable control path. NetMAT therefore turns persistent memory from an undifferentiated prompt resource into an auditable control primitive for agentic networks.

\bibliographystyle{IEEEtran}
\bibliography{refs}

\end{document}

%% file: revision_kit/tables/gpt_network_kpis.tex
\begin{table}[!t]
\caption{GPT-5.6-sol physical operating points.}
\label{tab:physical_kpis}
\centering
\scriptsize
\setlength{\tabcolsep}{2.2pt}
\renewcommand{\arraystretch}{0.98}
\resizebox{\columnwidth}{!}{%
\begin{tabular}{@{}clrr>{\columncolor{ProposedShade}}r>{\columncolor{GainShade}}r@{}}
\toprule
Cells & Metric & Raw & Score-free & NetMAT & $\Delta$ vs. Raw \\
\midrule
4 & PF utility $\uparrow$ & 268.009 & \BestValue{268.636} & \SecondValue{268.632} & \textbf{+0.623} \\
  & Rate (Mbps) $\uparrow$ & 455.965 & \BestValue{500.826} & \SecondValue{498.278} & \textbf{+42.313} \\
  & P5 rate (Mbps) $\uparrow$ & \BestValue{5.099} & \SecondValue{4.974} & 4.954 & $-0.145$ \\
  & Jain fairness $\uparrow$ & 0.6443 & \BestValue{0.6498} & \SecondValue{0.6492} & \textbf{+0.0049} \\
  & Interference (nW) $\downarrow$ & 0.035 & \SecondValue{0.028} & \BestValue{0.027} & \textbf{$-0.008$} \\
  & Average power (W/BS) $\downarrow$ & \BestValue{18.392} & 34.703 & \SecondValue{34.371} & \textbf{+15.979} \\
  & Peak power (W/BS) $\downarrow$ & \BestValue{31.849} & \SecondValue{39.811} & \SecondValue{39.811} & +7.962 \\
\midrule
7 & PF utility $\uparrow$ & 461.517 & \BestValue{462.847} & \SecondValue{462.827} & \textbf{+1.310} \\
  & Rate (Mbps) $\uparrow$ & 723.064 & \BestValue{726.075} & \SecondValue{724.138} & \textbf{+1.074} \\
  & P5 rate (Mbps) $\uparrow$ & 1.778 & \BestValue{1.847} & \SecondValue{1.832} & \textbf{+0.054} \\
  & Jain fairness $\uparrow$ & 0.5816 & \BestValue{0.5888} & \SecondValue{0.5884} & \textbf{+0.0068} \\
  & Interference (nW) $\downarrow$ & \BestValue{0.040} & \SecondValue{0.069} & \SecondValue{0.069} & +0.029 \\
  & Average power (W/BS) $\downarrow$ & \BestValue{18.685} & 31.623 & \SecondValue{31.292} & \textbf{+12.607} \\
  & Peak power (W/BS) $\downarrow$ & \BestValue{37.820} & \SecondValue{39.811} & \SecondValue{39.811} & +1.991 \\
\bottomrule
\end{tabular}%
}
\vspace{2pt}
\begin{minipage}{0.98\columnwidth}\footnotesize
Red bold and blue underlined entries are the best and second-best values among the displayed policies. The blue column identifies NetMAT, and the gray column reports NetMAT minus raw. Results use $n=20$ four-cell and $n=10$ seven-cell paired seeds. Complete method-level outcomes are reported in the supplementary material.
\end{minipage}
\end{table}

%% file: revision_kit/tables/long_horizon.tex
\begin{table}[!t]
\caption{Long-horizon NetMAT-minus-raw outcomes for GPT-5.6-sol.}
\label{tab:long_horizon}
\centering
\resizebox{\columnwidth}{!}{%
\begin{tabular}{@{}lcc@{}}
\toprule
Metric & 4 cells, 12 slots ($n=30$) & 7 cells, 8 slots ($n=15$) \\
\midrule
\rowcolor{ProposedShade}
\textbf{Final PF utility} & \BestValue{+0.812} [+0.549,+1.061] & +0.314 [-1.476,+1.822] \\
\rowcolor{ProposedShade}
\textbf{Mean aggregate rate (Mbps)} & \BestValue{+41.085} [+30.796,+50.420] & +8.902 [-26.326,+38.866] \\
Persistent P5 rate (Mbps) & -0.026 [-0.403,+0.309] & -0.099 [-0.478,+0.317] \\
Jain fairness & +0.0014 [-0.0085,+0.0116] & -0.0019 [-0.0167,+0.0138] \\
Same-RB interference (nW) & +1.498 [-1.560,+5.489] & +13.734 [-3.388,+37.573] \\
\rowcolor{GainShade}
\textbf{Average power (W/BS)} & \textbf{+15.212} [+14.263,+16.148] & \textbf{+12.370} [+11.311,+13.337] \\
\bottomrule
\end{tabular}
}
\vspace{2pt}
\begin{minipage}{0.98\columnwidth}\footnotesize
Entries are paired mean differences with pointwise 95\% bootstrap intervals. Blue rows identify the sustained utility and throughput gains, while the gray row exposes their power operating point.
\end{minipage}
\end{table}

%% file: refs.bib
@techreport{3gpp38901,
  author      = {{3GPP}},
  title       = {Study on Channel Model for Frequencies from 0.5 to 100 {GHz}},
  institution = {3rd Generation Partnership Project},
  number      = {TR 38.901 V19.4.0},
  month       = jun,
  year        = {2026},
  note        = {Release 19}
}

@techreport{itur2023imt2030,
  author      = {{International Telecommunication Union}},
  title       = {Framework and Overall Objectives of the Future Development of {IMT} for 2030 and Beyond},
  institution = {International Telecommunication Union},
  number      = {Recommendation ITU-R M.2160-0},
  month       = nov,
  year        = {2023}
}

@article{jiang2026agenticai,
  author  = {F. Jiang and C. Pan and K. Wang and P. Michiardi and O. A. Dobre and M. Debbah},
  title   = {From Large {AI} Models to Agentic {AI}: A Tutorial on Future Intelligent Communications},
  journal = {IEEE J. Sel. Areas Commun.},
  volume  = {44},
  pages   = {3507--3540},
  year    = {2026},
  doi     = {10.1109/JSAC.2026.3660010}
}

@article{shi2011wmmse,
  author  = {Q. Shi and M. Razaviyayn and Z.-Q. Luo and C. He},
  title   = {An Iteratively Weighted {MMSE} Approach to Distributed Sum-Utility Maximization for a {MIMO} Interfering Broadcast Channel},
  journal = {IEEE Trans. Signal Process.},
  volume  = {59},
  number  = {9},
  pages   = {4331--4340},
  month   = sep,
  year    = {2011},
  doi     = {10.1109/TSP.2011.2147784}
}

@article{nasir2019marl,
  author  = {Y. S. Nasir and D. Guo},
  title   = {Multi-Agent Deep Reinforcement Learning for Dynamic Power Allocation in Wireless Networks},
  journal = {IEEE J. Sel. Areas Commun.},
  volume  = {37},
  number  = {10},
  pages   = {2239--2250},
  month   = oct,
  year    = {2019},
  doi     = {10.1109/JSAC.2019.2933973}
}

@article{lu2021channel,
  author  = {Z. Lu and C. Zhong and M. C. Gursoy},
  title   = {Dynamic Channel Access and Power Control in Wireless Interference Networks via Multi-Agent Deep Reinforcement Learning},
  journal = {IEEE Trans. Veh. Technol.},
  volume  = {71},
  number  = {2},
  pages   = {1588--1601},
  year    = {2022},
  doi     = {10.1109/TVT.2021.3131534}
}

@inproceedings{wu2024netllm,
  author    = {D. Wu and X. Wang and Y. Qiao and Z. Wang and J. Jiang and S. Cui and F. Wang},
  title     = {{NetLLM}: Adapting Large Language Models for Networking},
  booktitle = {Proc. ACM SIGCOMM Conf.},
  pages     = {661--678},
  month     = aug,
  year      = {2024},
  doi       = {10.1145/3651890.3672268}
}

@article{lee2026llmra,
  author  = {W. Lee and J. Park},
  title   = {{LLM}-Empowered Resource Allocation in Wireless Communications Systems},
  journal = {IEEE Access},
  volume  = {14},
  pages   = {15260--15272},
  year    = {2026},
  doi     = {10.1109/ACCESS.2026.3655801}
}

@inproceedings{yao2023react,
  author    = {S. Yao and J. Zhao and D. Yu and N. Du and I. Shafran and K. Narasimhan and Y. Cao},
  title     = {{ReAct}: Synergizing Reasoning and Acting in Language Models},
  booktitle = {Proc. Int. Conf. Learn. Represent.},
  year      = {2023}
}

@inproceedings{park2023generative,
  author    = {J. S. Park and J. O'Brien and C. J. Cai and M. R. Morris and P. Liang and M. S. Bernstein},
  title     = {Generative Agents: Interactive Simulacra of Human Behavior},
  booktitle = {Proc. ACM Symp. User Interface Softw. Technol.},
  pages     = {1--22},
  year      = {2023},
  doi       = {10.1145/3586183.3606763}
}

@inproceedings{shinn2023reflexion,
  author    = {N. Shinn and F. Cassano and A. Gopinath and K. Narasimhan and S. Yao},
  title     = {Reflexion: Language Agents with Verbal Reinforcement Learning},
  booktitle = {Adv. Neural Inf. Process. Syst.},
  volume    = {36},
  pages     = {8634--8652},
  year      = {2023},
  doi       = {10.52202/075280-0377}
}

@inproceedings{wu2024autogen,
  author    = {Q. Wu and G. Bansal and J. Zhang and Y. Wu and B. Li and E. Zhu and L. Jiang and X. Zhang and S. Zhang and J. Liu and A. H. Awadallah and R. W. White and D. Burger and C. Wang},
  title     = {{AutoGen}: Enabling Next-Gen {LLM} Applications via Multi-Agent Conversations},
  booktitle = {Proc. Conf. Lang. Model.},
  year      = {2024}
}

@inproceedings{li2023camel,
  author    = {G. Li and H. A. A. K. Hammoud and H. Itani and D. Khizbullin and B. Ghanem},
  title     = {{CAMEL}: Communicative Agents for ``Mind'' Exploration of Large Language Model Society},
  booktitle = {Adv. Neural Inf. Process. Syst.},
  volume    = {36},
  pages     = {51991--52008},
  year      = {2023},
  doi       = {10.52202/075280-2264}
}

@article{packer2023memgpt,
  author  = {C. Packer and S. Wooders and K. Lin and V. Fang and S. G. Patil and I. Stoica and J. E. Gonzalez},
  title   = {{MemGPT}: Towards {LLM}s as Operating Systems},
  journal = {arXiv preprint arXiv:2310.08560},
  year    = {2023}
}

@inproceedings{wu2026amp,
  author    = {J. Wu and M. Hu and J. Zhu and J. Wang and Y. Jin},
  title     = {Agent-Memory Protocol: A Privacy-Focused Protocol for {LLM} Agents and User Memory Interaction},
  booktitle = {Proc. 2nd AAAI Bridge Program on AI for Medicine and Healthcare},
  series    = {Proc. Mach. Learn. Res.},
  volume    = {317},
  pages     = {293--301},
  year      = {2026}
}

@inproceedings{abdurahman2026eti,
  author    = {S. Abdurahman and E. Ishii and K. Margatina and D. Bhargavi and M. Sunkara and Y. Zhang},
  title     = {Explicit Trait Inference for Multi-Agent Coordination},
  booktitle = {Proc. Annu. Meeting Assoc. Comput. Linguistics},
  volume    = {1},
  pages     = {1670--1704},
  year      = {2026},
  doi       = {10.18653/v1/2026.acl-long.77}
}

@article{holm1979simple,
  author  = {S. Holm},
  title   = {A Simple Sequentially Rejective Multiple Test Procedure},
  journal = {Scand. J. Stat.},
  volume  = {6},
  number  = {2},
  pages   = {65--70},
  year    = {1979},
  doi     = {10.2307/4615733}
}

@book{efron1993bootstrap,
  author    = {B. Efron and R. J. Tibshirani},
  title     = {An Introduction to the Bootstrap},
  publisher = {Chapman \& Hall},
  address   = {New York, NY, USA},
  year      = {1993}
}

@article{kelly1998pf,
  author  = {F. P. Kelly and A. K. Maulloo and D. K. H. Tan},
  title   = {Rate Control for Communication Networks: Shadow Prices, Proportional Fairness and Stability},
  journal = {J. Oper. Res. Soc.},
  volume  = {49},
  number  = {3},
  pages   = {237--252},
  year    = {1998},
  doi     = {10.1057/palgrave.jors.2600523}
}

@inproceedings{foerster2016communicate,
  author    = {J. Foerster and I. A. Assael and N. de Freitas and S. Whiteson},
  title     = {Learning to Communicate with Deep Multi-Agent Reinforcement Learning},
  booktitle = {Adv. Neural Inf. Process. Syst.},
  volume    = {29},
  year      = {2016}
}

@inproceedings{lowe2017maddpg,
  author    = {R. Lowe and Y. Wu and A. Tamar and J. Harb and P. Abbeel and I. Mordatch},
  title     = {Multi-Agent Actor-Critic for Mixed Cooperative-Competitive Environments},
  booktitle = {Adv. Neural Inf. Process. Syst.},
  volume    = {30},
  year      = {2017}
}

@article{shao2024wirelessllm,
  author  = {J. Shao and J. Tong and Q. Wu and W. Guo and Z. Li and Z. Lin and J. Zhang},
  title   = {{WirelessLLM}: Empowering Large Language Models Towards Wireless Intelligence},
  journal = {J. Commun. Inf. Netw.},
  volume  = {9},
  number  = {2},
  pages   = {99--112},
  year    = {2024},
  doi     = {10.23919/JCIN.2024.10582827}
}

@article{zou2025telecomgpt,
  author  = {H. Zou and Q. Zhao and Y. Tian and L. Bariah and F. Bader and T. Lestable and M. Debbah},
  title   = {{TelecomGPT}: A Framework to Build Telecom-Specific Large Language Models},
  journal = {IEEE Trans. Mach. Learn. Commun. Netw.},
  volume  = {3},
  pages   = {948--975},
  year    = {2025},
  doi     = {10.1109/TMLCN.2025.3593184}
}

@inproceedings{ichter2023saycan,
  author    = {B. Ichter and others},
  title     = {Do As {I} Can, Not As {I} Say: Grounding Language in Robotic Affordances},
  booktitle = {Proc. Conf. Robot Learn.},
  series    = {Proc. Mach. Learn. Res.},
  volume    = {205},
  pages     = {287--318},
  year      = {2023}
}

@inproceedings{he2024words,
  author    = {J. He and S. Chen and F. Zhang and Z. Yang},
  title     = {From Words to Actions: Unveiling the Theoretical Underpinnings of {LLM}-Driven Autonomous Systems},
  booktitle = {Proc. Int. Conf. Mach. Learn.},
  series    = {Proc. Mach. Learn. Res.},
  volume    = {235},
  pages     = {17807--17841},
  year      = {2024}
}

@article{zhong2024memorybank,
  author  = {W. Zhong and L. Guo and Q. Gao and H. Ye and Y. Wang},
  title   = {{MemoryBank}: Enhancing Large Language Models with Long-Term Memory},
  journal = {Proc. AAAI Conf. Artif. Intell.},
  volume  = {38},
  number  = {17},
  pages   = {19724--19731},
  year    = {2024},
  doi     = {10.1609/aaai.v38i17.29946}
}

@inproceedings{wang2023longmem,
  author    = {W. Wang and L. Dong and H. Cheng and X. Liu and X. Yan and J. Gao and F. Wei},
  title     = {Augmenting Language Models with Long-Term Memory},
  booktitle = {Adv. Neural Inf. Process. Syst.},
  volume    = {36},
  pages     = {74530--74543},
  year      = {2023},
  doi       = {10.52202/075280-3259}
}

@inproceedings{sharma2024sycophancy,
  author    = {M. Sharma and others},
  title     = {Towards Understanding Sycophancy in Language Models},
  booktitle = {Proc. Int. Conf. Learn. Represent.},
  year      = {2024}
}

@inproceedings{perez2023behaviors,
  author    = {E. Perez and others},
  title     = {Discovering Language Model Behaviors with Model-Written Evaluations},
  booktitle = {Findings Assoc. Comput. Linguistics: ACL},
  pages     = {13387--13434},
  year      = {2023},
  doi       = {10.18653/v1/2023.findings-acl.847}
}

@inproceedings{kusner2017counterfactual,
  author    = {M. J. Kusner and J. Loftus and C. Russell and R. Silva},
  title     = {Counterfactual Fairness},
  booktitle = {Adv. Neural Inf. Process. Syst.},
  volume    = {30},
  year      = {2017}
}

@inproceedings{du2024debate,
  author    = {Y. Du and S. Li and A. Torralba and J. B. Tenenbaum and I. Mordatch},
  title     = {Improving Factuality and Reasoning in Language Models through Multiagent Debate},
  booktitle = {Proc. Int. Conf. Mach. Learn.},
  series    = {Proc. Mach. Learn. Res.},
  volume    = {235},
  pages     = {11733--11763},
  year      = {2024}
}

@article{foschini1993distributed,
  author  = {G. J. Foschini and Z. Miljanic},
  title   = {A Simple Distributed Autonomous Power Control Algorithm and Its Convergence},
  journal = {IEEE Trans. Veh. Technol.},
  volume  = {42},
  number  = {4},
  pages   = {641--646},
  month   = nov,
  year    = {1993},
  doi     = {10.1109/25.260747}
}

@article{yates1995framework,
  author  = {R. D. Yates},
  title   = {A Framework for Uplink Power Control in Cellular Radio Systems},
  journal = {IEEE J. Sel. Areas Commun.},
  volume  = {13},
  number  = {7},
  pages   = {1341--1347},
  month   = sep,
  year    = {1995},
  doi     = {10.1109/49.414651}
}

@article{saltzer1975protection,
  author  = {J. H. Saltzer and M. D. Schroeder},
  title   = {The Protection of Information in Computer Systems},
  journal = {Proc. IEEE},
  volume  = {63},
  number  = {9},
  pages   = {1278--1308},
  month   = sep,
  year    = {1975},
  doi     = {10.1109/PROC.1975.9939}
}

@article{denning1976lattice,
  author  = {D. E. Denning},
  title   = {A Lattice Model of Secure Information Flow},
  journal = {Commun. ACM},
  volume  = {19},
  number  = {5},
  pages   = {236--243},
  month   = may,
  year    = {1976},
  doi     = {10.1145/360051.360056}
}

@inproceedings{veitch2021invariance,
  author    = {V. Veitch and A. D'Amour and S. Yadlowsky and J. Eisenstein},
  title     = {Counterfactual Invariance to Spurious Correlations in Text Classification},
  booktitle = {Adv. Neural Inf. Process. Syst.},
  volume    = {34},
  pages     = {16196--16208},
  year      = {2021}
}

@inproceedings{ribeiro2020checklist,
  author    = {M. T. Ribeiro and T. Wu and C. Guestrin and S. Singh},
  title     = {Beyond Accuracy: Behavioral Testing of {NLP} Models with {CheckList}},
  booktitle = {Proc. Annu. Meeting Assoc. Comput. Linguistics},
  pages     = {4902--4912},
  month     = jul,
  year      = {2020},
  doi       = {10.18653/v1/2020.acl-main.442}
}

@article{shen2026revolutionizing,
  author  = {Xuemin Shen and Xinyu Huang and Jianzhe Xue and Conghao Zhou and Xiufang Shi and Weihua Zhuang},
  title   = {Revolutionizing {QoE}-Driven Network Management with Digital Agents in {6G}},
  journal = {IEEE Communications Magazine},
  volume  = {64},
  number  = {2},
  pages   = {66--73},
  month   = feb,
  year    = {2026},
  doi     = {10.1109/MCOM.001.2400679}
}

@article{zheng2026networking,
  author  = {Jinkai Zheng and Tom H. Luan and Guanjie Li and Haixia Peng and Nan Cheng and Xuemin Shen},
  title   = {Networking Intelligent Agents at Scale: The Vision of Internet of Agents},
  journal = {IEEE Network},
  pages   = {1--9},
  month   = mar,
  year    = {2026},
  doi     = {10.1109/MNET.2026.3669571}
}
